\documentclass[sigconf,nonacm]{acmart}
\usepackage{booktabs,colortbl,bm,tikz,pgfplots,pifont}
\usetikzlibrary{arrows.meta,calc,shapes.geometric}
\pgfplotsset{compat=1.18}
\usepgfplotslibrary{fillbetween}
\definecolor{tbInk}{HTML}{263445}
\definecolor{tbBlue}{HTML}{3B6EA8}
\definecolor{tbRed}{HTML}{C53030}
\definecolor{tbGray}{HTML}{737373}
\definecolor{tbDark}{HTML}{22445E}
\newcommand{\gc}[1]{\textcolor{tbGray}{#1}}
\newcommand{\oursrow}{\rowcolor{tbRed!8}}
\newcommand{\lightrule}{\arrayrulecolor{black!22}\specialrule{.3pt}{1pt}{1pt}\arrayrulecolor{black}}
\newcommand{\ours}{\texttt{Onset}}
\newcommand{\nCostNoneOne}{0.234}
\newcommand{\nCostStartTwo}{0.336}
\newcommand{\nCostStartVsNoneTwo}{0.076}
\newcommand{\nCostStartVsNoneTwoCI}{[+0.063, +0.089]}

\newcommand{\nCovLateFour}{0.475}

\newcommand{\nCovStartFour}{0.502}

\newcommand{\nDForeVsStartFour}{0.009}

\newcommand{\nDIgVsFixedFour}{0.003}
\newcommand{\nDIgVsFixedFourCI}{[$-$0.006, +0.001]}

\newcommand{\nDStartVsLateEight}{0.006}
\newcommand{\nDStartVsLateEightCI}{[$-$0.001, +0.013]}

\newcommand{\nDStartVsLateFour}{0.016}
\newcommand{\nDStartVsLateFourCI}{[+0.008, +0.025]}

\newcommand{\nDStartVsNoneFour}{0.162}
\newcommand{\nDStartVsNoneFourCI}{[+0.147, +0.177]}

\newcommand{\nDVoiVsIgLateFour}{0.005}
\newcommand{\nDVoiVsIgLateFourCI}{[+0.002, +0.009]}

\newcommand{\nEvEightPages}{54.6}
\newcommand{\nEvOnePage}{36.6}
\newcommand{\nForeMax}{0.009}
\newcommand{\nFracLateBetterFour}{3.7}
\newcommand{\nFracStartBetterFour}{6.9}
\newcommand{\nFracTieFour}{89.4}
\newcommand{\nHazardOne}{0.397}
\newcommand{\nHazardTwo}{0.126}

\newcommand{\nIntNoneFour}{0.389}

\newcommand{\nIntStartFour}{0.779}

\newcommand{\nKFourForeEight}{0.024}
\newcommand{\nKFourHalfEight}{0.016}
\newcommand{\nKFourHalfEightAbs}{0.314}
\newcommand{\nKFourHalfEightCI}{[+0.005, +0.028]}

\newcommand{\nKFourStartEight}{0.298}
\newcommand{\nKTwoLateFour}{0.022}
\newcommand{\nKTwoLateFourCI}{[+0.009, +0.036]}

\newcommand{\nKTwoStartFour}{0.552}
\newcommand{\nMeanK}{2.89}
\newcommand{\nNDocs}{156,956}
\newcommand{\nNKFour}{186}
\newcommand{\nNKThree}{215}
\newcommand{\nNKTwo}{391}
\newcommand{\nNReadings}{2,289}
\newcommand{\nNTest}{792}
\newcommand{\nNValid}{329}

\newcommand{\nSrchLateEight}{6.29}

\newcommand{\nSrchNoneEight}{6.46}
\newcommand{\nSrchNoneFour}{3.51}

\newcommand{\nSrchStartEight}{5.14}
\newcommand{\nSrchStartFour}{2.93}

\newcommand{\nSuccHalfFour}{0.434}

\newcommand{\nSuccLateFour}{0.429}

\newcommand{\nSuccNoneEight}{0.303}
\newcommand{\nSuccNoneFour}{0.283}
\newcommand{\nSuccNoneOne}{0.234}
\newcommand{\nSuccNoneTwo}{0.260}

\newcommand{\nSuccOracleFour}{0.520}

\newcommand{\nSuccStartFour}{0.446}
\newcommand{\nSuccStartOne}{0.336}



\begin{document}
\title{Clarification Timing under a Fixed Search Budget}

\thanks{WSDM 2027 DeepSearch Oral Presentation.}
\author{Zhimei Chen}
\affiliation{\institution{Independent Researcher}\country{China}}
\email{zhimeichen.ai@gmail.com}
\author{Mu Chen}
\affiliation{\institution{Mohamed bin Zayed University of Artificial Intelligence}\country{United Arab Emirates}}
\email{mu.chen@mbzuai.ac.ae}
\authornote{Corresponding author.}

\begin{abstract}
Top-leading solutions for deep search let an agent issue many searches on behalf of a user and return a grounded answer, and increasingly let it ask a clarifying question when a request admits several readings. The agent must then decide when to ask: before the first search, or after a round of exploration, on the presumption that what it finds will make the question better informed. Whether this presumption holds matters, because searches and user turns are both metered, and exploration draws on the same budget that later has to find the evidence for the reading the user holds. However, a search queries the corpus and not the user. When the agent and the user share a prior over readings, search results show which readings have retrievable evidence and say nothing about which one the user means. In end-to-end evaluations the moment of asking changes together with the model, the question and the number of searches, so its effect stays confounded. To solve this problem, we present Onset, a controlled protocol that moves one yes/no clarifying question along a fixed search budget and holds everything else constant, using real ambiguous questions, a static corpus of real web-search snippets, a preset oracle answerer and exact evaluation over the hidden intent. On 792 test questions with four searches, asking first raises success from 0.283 to 0.446, and asking after three searches gives up 0.016 of this gain, all of it through lost evidence. With a free question and a uniform prior the loss is no longer detectable at eight searches, and in an exploratory subgroup analysis it reverses for questions with four or more readings. The experiment involves no language model and no human, and characterizes the decision rather than any deployed agent. Our protocol also provides insights into budgeting user interaction in agentic search, and its code and results will be released.
\end{abstract}


\maketitle

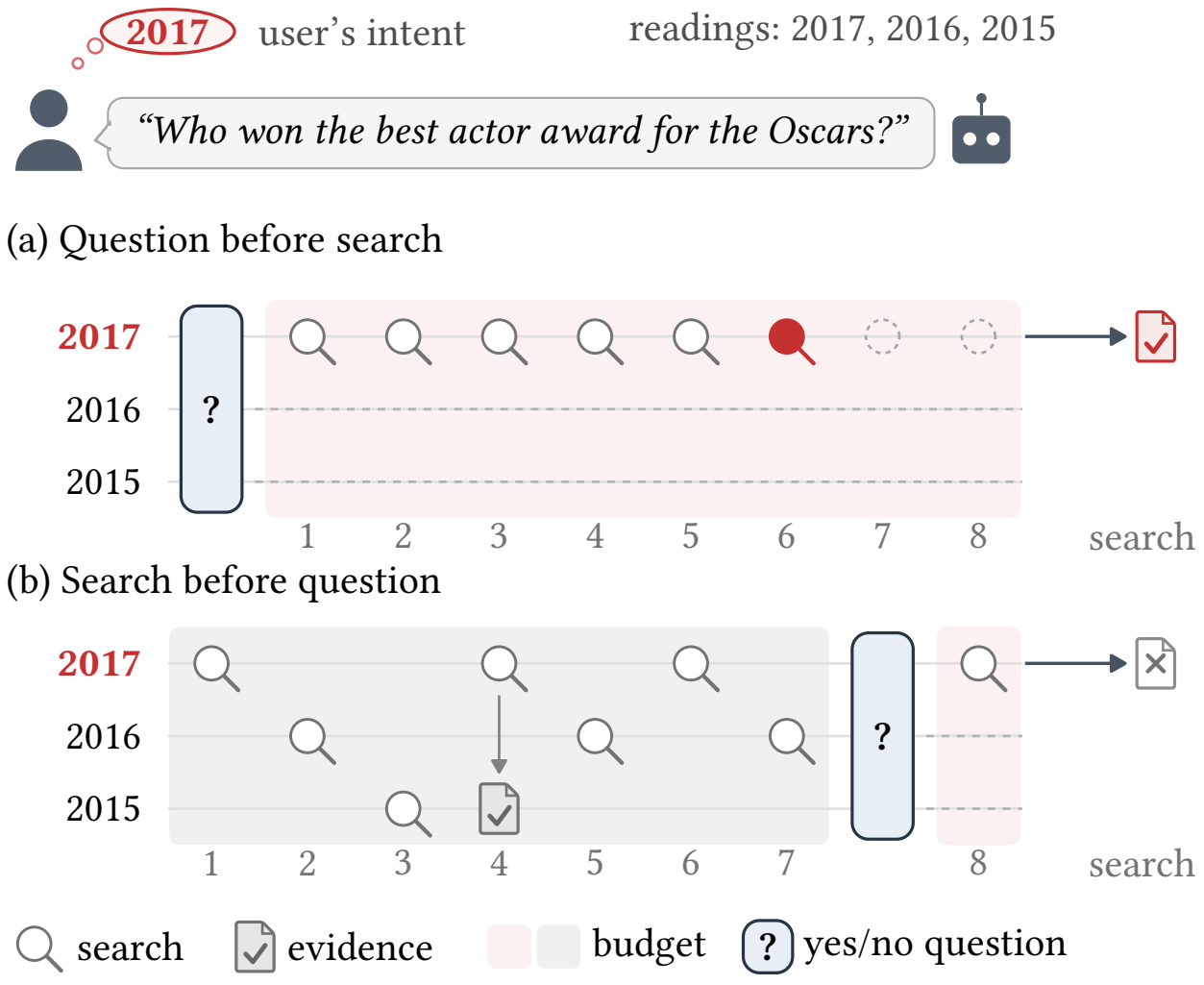
\begin{figure}[t]
\centering
\begin{tikzpicture}[x=1cm,y=1cm,font=\small,
  miss/.style={draw=black!55,line width=.55pt,fill=white},
  axisl/.style={black!45,line width=.5pt},
  rowl/.style={anchor=east,inner sep=1pt},
  bub/.style={draw=tbInk,line width=.6pt,fill=tbBlue!12,rounded corners=3.2pt}]
\def\dx{0.66}\def\xo{1.42}
\newcommand{\lens}[3]{
  \draw[#3] ({\xo+\dx*#1},#2) circle (0.115);
  \draw[black!55,line width=.8pt,line cap=round] ({\xo+\dx*#1+0.085},{#2-0.085}) -- ({\xo+\dx*#1+0.185},{#2-0.185});}
\newcommand{\doc}[4]{
  \draw[draw=#3,fill=#4,line width=.6pt,rounded corners=.5pt] (#1-0.13,#2-0.17) -- (#1-0.13,#2+0.17) -- (#1+0.05,#2+0.17) -- (#1+0.13,#2+0.09) -- (#1+0.13,#2-0.17) -- cycle;
  \draw[draw=#3,line width=.5pt] (#1+0.05,#2+0.17) -- (#1+0.05,#2+0.09) -- (#1+0.13,#2+0.09);}
\newcommand{\tick}[3]{\draw[#3,line width=.9pt,line cap=round,line join=round] (#1-0.065,#2-0.02) -- (#1-0.015,#2-0.075) -- (#1+0.07,#2+0.04);}
\newcommand{\person}[2]{
  \fill[tbInk!80] (#1,#2) circle (0.13);
  \fill[tbInk!80] ({#1-0.23},{#2-0.43}) .. controls ({#1-0.23},{#2-0.14}) and ({#1+0.23},{#2-0.14}) .. ({#1+0.23},{#2-0.43}) -- cycle;}
\newcommand{\agent}[2]{
  \draw[tbInk!80,line width=.6pt] (#1,{#2+0.17}) -- (#1,{#2+0.27});
  \fill[tbInk!80] (#1,{#2+0.29}) circle (0.035);
  \fill[tbInk!80,rounded corners=1.6pt] ({#1-0.2},{#2-0.16}) rectangle ({#1+0.2},{#2+0.17});
  \fill[white] ({#1-0.08},{#2+0.01}) circle (0.045);
  \fill[white] ({#1+0.08},{#2+0.01}) circle (0.045);}
\newcommand{\slots}[4]{
  \fill[#4,rounded corners=2pt] ({\xo+\dx*#1-0.29},{#3-1.25}) rectangle ({\xo+\dx*#2+0.29},{#3+0.25});}
\person{0.3}{6.02}
\node[draw=black!35,fill=black!4,rounded corners=3pt,inner xsep=5pt,inner ysep=3pt,anchor=west] (q) at (0.7,5.85)
  {\textit{``Who won the best actor award for the Oscars?''}};
\draw[black!35,fill=black!4,line width=.5pt] (0.62,5.80) -- (0.72,5.92) -- (0.72,5.74) -- cycle;
\agent{6.72}{5.8}
\fill[black!4] (0.71,5.76) rectangle (0.75,5.9);
\draw[tbRed!70,fill=white,line width=.5pt] (0.5,6.33) circle (0.035);
\draw[tbRed!70,fill=white,line width=.5pt] (0.62,6.45) circle (0.05);
\node[draw=tbRed,line width=.6pt,fill=tbRed!6,ellipse,inner xsep=1pt,inner ysep=0.5pt,text=tbRed] at (1.12,6.55) {\textbf{2017}};
\node[anchor=west,inner sep=1pt,text=black!70] at (1.7,6.55) {user's intent};
\node[anchor=west,inner sep=1pt,text=black!70] at (4.25,6.55) {readings: 2017, 2016, 2015};
\node[anchor=west,inner sep=0pt] at (0.0,5.1) {(a) Question before search};
\slots{1}{8}{4.45}{tbRed!7}
\foreach \yy in {4.45,3.95,3.45}{
  \draw[black!12,line width=.5pt] (\xo-0.3,\yy) -- ({\xo+\dx*8+0.3},\yy);}
\node[rowl,text=tbRed] at (0.98,4.45) {\textbf{2017}};
\node[rowl] at (0.98,3.95) {2016};
\node[rowl] at (0.98,3.45) {2015};
\draw[black!30,line width=.5pt,dash pattern=on 1.5pt off 1.5pt] ({\xo+0.3},3.95) -- ({\xo+\dx*8+0.3},3.95);
\draw[black!30,line width=.5pt,dash pattern=on 1.5pt off 1.5pt] ({\xo+0.3},3.45) -- ({\xo+\dx*8+0.3},3.45);
\node[bub,minimum width=0.42cm,minimum height=1.42cm,inner sep=0pt] at (\xo,3.95) {\textbf{?}};
\foreach \i in {1,...,5}{\lens{\i}{4.45}{miss}}
\draw[tbRed,line width=.55pt,fill=tbRed] ({\xo+\dx*6},4.45) circle (0.115);
\draw[tbRed,line width=.8pt,line cap=round] ({\xo+\dx*6+0.085},{4.45-0.085}) -- ({\xo+\dx*6+0.185},{4.45-0.185});
\foreach \i in {7,8}{\draw[black!35,line width=.5pt,dash pattern=on 1pt off 1pt] ({\xo+\dx*\i},4.45) circle (0.115);}
\doc{7.92}{4.45}{tbRed}{tbRed!10}\tick{7.92}{4.42}{tbRed}
\draw[-{Triangle[round,length=1.3mm,width=1.4mm]},tbInk!85,line width=.65pt] ({\xo+\dx*8+0.32},4.45) -- (7.72,4.45);
\node[anchor=west,inner sep=0pt] at (0.0,2.75) {(b) Search before question};
\slots{0}{6}{2.2}{black!6}
\slots{8}{8}{2.2}{tbRed!7}
\foreach \yy in {2.2,1.7,1.2}{
  \draw[black!12,line width=.5pt] (\xo-0.3,\yy) -- ({\xo+\dx*8+0.3},\yy);}
\node[rowl,text=tbRed] at (0.98,2.2) {\textbf{2017}};
\node[rowl] at (0.98,1.7) {2016};
\node[rowl] at (0.98,1.2) {2015};
\lens{0}{2.2}{miss}\lens{1}{1.7}{miss}\lens{2}{1.2}{miss}
\lens{3}{2.2}{miss}\lens{4}{1.7}{miss}\lens{5}{2.2}{miss}\lens{6}{1.7}{miss}
\doc{\xo+\dx*3}{1.2}{black!55}{black!10}\tick{\xo+\dx*3}{1.17}{black!60}
\draw[-{Triangle[round,length=1.1mm,width=1.2mm]},black!50,line width=.5pt] ({\xo+\dx*3},1.98) -- ({\xo+\dx*3},1.44);
\node[bub,minimum width=0.42cm,minimum height=1.42cm,inner sep=0pt] at ({\xo+\dx*7},1.7) {\textbf{?}};
\draw[black!30,line width=.5pt,dash pattern=on 1.5pt off 1.5pt] ({\xo+\dx*7+0.3},1.7) -- ({\xo+\dx*8+0.3},1.7);
\draw[black!30,line width=.5pt,dash pattern=on 1.5pt off 1.5pt] ({\xo+\dx*7+0.3},1.2) -- ({\xo+\dx*8+0.3},1.2);
\lens{8}{2.2}{miss}
\doc{7.92}{2.2}{black!45}{white}
\draw[black!55,line width=.8pt,line cap=round] (7.865,2.145) -- (7.975,2.255) (7.865,2.255) -- (7.975,2.145);
\draw[-{Triangle[round,length=1.3mm,width=1.4mm]},tbInk!85,line width=.65pt] ({\xo+\dx*8+0.32},2.2) -- (7.72,2.2);
\foreach \i in {1,...,8}{\node[inner sep=0pt,text=black!55] at ({\xo+\dx*\i},3.08) {\i};}
\foreach \i [evaluate=\i as \p using int(\i-1)] in {1,...,7}{\node[inner sep=0pt,text=black!55] at ({\xo+\dx*\p},0.83) {\i};}
\node[inner sep=0pt,text=black!55] at ({\xo+\dx*8},0.83) {8};
\node[anchor=west,inner sep=0pt,text=black!55] at (7.45,3.08) {search};
\node[anchor=west,inner sep=0pt,text=black!55] at (7.45,0.83) {search};
\draw[miss] (0.2,0.27) circle (0.115);
\draw[black!55,line width=.8pt,line cap=round] (0.285,0.185) -- (0.385,0.085);
\node[anchor=west,inner sep=1pt] at (0.45,0.25) {search};
\doc{1.72}{0.25}{black!55}{black!10}\tick{1.72}{0.22}{black!60}
\node[anchor=west,inner sep=1pt] at (1.9,0.25) {evidence};
\fill[tbRed!7,rounded corners=1.5pt] (3.32,0.1) rectangle (3.62,0.4);
\fill[black!6,rounded corners=1.5pt] (3.66,0.1) rectangle (3.96,0.4);
\node[anchor=west,inner sep=1pt] at (4.0,0.25) {budget};
\node[bub,minimum width=0.34cm,minimum height=0.36cm,inner sep=0pt] at (5.25,0.25) {\textbf{?}};
\node[anchor=west,inner sep=1pt] at (5.45,0.25) {yes/no question};
\end{tikzpicture}
\caption{Under a shared prior, search reveals which readings have evidence and never which reading the user holds. (a) A question before search sends the whole budget of eight searches to the user's reading, and its evidence appears at the sixth search. (b) Seven exploratory searches surface evidence for another reading, and the one search left after the question misses the user's reading.}
\Description{A user asks an agent an ambiguous question while holding the reading 2017 in mind. Below, two timelines over the same question with three readings. In the first, a clarifying question precedes eight searches that all go to the user's reading and the sixth finds evidence. In the second, seven searches are spread over three readings before the question and the last search finds nothing.}
\label{fig:teaser}
\end{figure}

\section{Introduction}
Recently, there has been a trend of delegating open-ended information needs to deep search agents, which plan a question, issue dozens of searches, read what they find and write a grounded answer~\cite{xi2025survey,zhang2025web,nakano2021webgpt,jin2025searchr1,zheng2025deepresearcher}. A request such as ``Who won the best actor award for the Oscars?'' has one reading per ceremony, and the user means only one of them. We call each candidate interpretation a \textit{reading} and the one the user holds the \textit{intent}. Clarifying questions resolve such requests in conversational search~\cite{aliannejadi2019asking,zamani2020generating,keyvan2022how}, and recent benchmarks report that search agents ask too rarely and gain when they do~\cite{deng2025interactcomp,huang2026clarify,tao2026discobench}. An agent can place the question at one of two moments, before the first search or after a round of exploration, and the second choice rests on the presumption that exploring first lets the agent ask a better-informed question.

However, one concern naturally arises: a search queries the corpus, not the user. Figure~\ref{fig:teaser} tests the presumption on a real test question with three readings and a budget of eight searches. In Figure~\ref{fig:teaser}(a) the agent asks whether the user means 2017 before it searches, all searches then go to that reading, and its evidence appears at the sixth search. In Figure~\ref{fig:teaser}(b) the agent spreads seven searches over the three readings, surfaces evidence for 2015, which the user never meant, and its single remaining search after the question misses. Both agents learn the intent from the same answer. More importantly, when the agent and the user share one prior over readings, retrieved evidence leaves that prior untouched, because it shows which readings are answerable and carries no signal about the user. Exploration can therefore improve a question only through answerability, and it pays for this with the budget that has to find the evidence. This trade-off is hard to see in end-to-end benchmarks, where the moment of asking changes together with the model, the wording of the question and the number of searches. Timing has been isolated for long-horizon task agents by injecting a clarification at controlled steps~\cite{gulati2026ask}, where a late answer wastes executed actions, but in search the presumption is different, since exploration is expected to improve the question itself. The trade-off matters now because research agents meter both searches and user turns~\cite{feng2026idrbench}, so a mistimed question spends two scarce resources at once.

In this work, we present \ours, a controlled protocol that isolates the moment of one clarifying question, and we rethink clarification timing in three aspects. First, episodes come from real data: ambiguous questions with annotated readings and a corpus of real web-search snippets, so that answerability is measured and not assumed. Second, all policies share the prior, the search rule and the total budget, and differ only in when they ask and which yes/no question they choose, so that any difference is attributable to timing or selection. The budget is matched because unequal search budgets alone can produce apparent gains~\cite{own_parity}. Third, each policy is evaluated exactly over the prior and the answers, so that no difference arises from sampling the user.

Our study exhibits several compelling facets. First, one question at the start lifts success from \nSuccNoneFour\ to \nSuccStartFour\ under four searches, and the same question asked after three searches reaches \nSuccLateFour. Second, intent accuracy is identical at every timing (\nIntStartFour), so the whole loss of a late question is lost evidence, and perfect foresight of answerability recovers at most \nForeMax. Third, the ordering is conditional: the loss is no longer detectable at eight searches, and for questions with four or more readings a question after half of an eight-search budget is better by \nKFourHalfEight. Information-gain selection does not improve on a fixed single-reading question.

\begin{figure*}[t]
\centering
\begin{tikzpicture}[x=1cm,y=1cm,font=\small,
  panel/.style={fill=black!4,rounded corners=4pt},
  card/.style={draw=black!40,fill=white,rounded corners=2pt,line width=.5pt,inner sep=2.5pt},
  flow/.style={-{Triangle[round,length=1.5mm,width=1.6mm]},tbInk!85,line width=.75pt},
  thin/.style={-{Triangle[round,length=1.2mm,width=1.3mm]},tbInk!75,line width=.6pt}]
\fill[panel] (0,0) rectangle (5.6,3.6);
\fill[panel] (6.2,0) rectangle (11.55,3.6);
\fill[panel] (12.15,0) rectangle (17.75,3.6);
\node[anchor=west,inner sep=0pt] at (0.15,3.32) {\textbf{(1) Episode Construction}};
\node[anchor=west,inner sep=0pt] at (6.35,3.32) {\textbf{(2) Budgeted Policies}};
\node[anchor=west,inner sep=0pt] at (12.3,3.32) {\textbf{(3) Exact Evaluation}};
\node[card,anchor=west,align=left] (q) at (0.15,2.3) {\textit{best actor,}\\\textit{Oscars?}};
\foreach \lab/\yy/\nm in {2017/2.78/a,2016/2.3/b,2015/1.82/c}{
  \node[card,anchor=west,minimum width=0.85cm] (r\nm) at (2.15,\yy) {\lab};
  \draw[thin] (q.east) -- (r\nm.west);
  \node[inner sep=0pt,font=\small,text=tbBlue] at (3.41,\yy) {1/3};}
\node[inner sep=0pt] at (3.41,3.08) {$\bm{p}$};
\foreach \yy/\hit in {2.78/6,2.3/0,1.82/2}{
  \foreach \c in {1,...,8}{
    \ifnum\c=\hit \fill[tbInk!80] (3.84+\c*0.19,\yy-0.11) rectangle ++(0.165,0.22);
    \else \draw[black!35,fill=white,line width=.35pt] (3.84+\c*0.19,\yy-0.11) rectangle ++(0.165,0.22);\fi}}
\node[inner sep=0pt] at (4.78,3.08) {page};
\node[inner sep=0pt,text=black!60] at (4.11,1.48) {1};
\node[inner sep=0pt,text=black!60] at (5.44,1.48) {8};
\draw[draw=black!45,fill=white,line width=.5pt] (0.35,0.38) rectangle (1.75,1.02);
\draw[draw=black!45,fill=white,line width=.5pt] (1.05,1.02) ellipse (0.7 and 0.12);
\draw[draw=black!45,line width=.5pt] (0.35,0.38) arc (180:360:0.7 and 0.12);
\node[inner sep=0pt] at (1.05,0.66) {snippets};
\node[card] (bm) at (2.85,0.7) {BM25};
\draw[thin] (1.77,0.7) -- (bm.west);
\draw[thin] (bm.east) -- (4.78,0.7) -- (4.78,1.3);
\node[anchor=west,inner sep=0pt] at (3.5,0.42) {evidence by page};
\foreach \i in {0,...,7}{
  \draw[draw=black!55,fill=white,line width=.55pt] (6.95+\i*0.5,2.52) circle (0.105);
  \draw[black!55,line width=.75pt,line cap=round] (6.95+\i*0.5+0.078,2.52-0.078) -- (6.95+\i*0.5+0.17,2.52-0.17);}
\draw[black!45,line width=.5pt,-{Triangle[round,length=1.2mm,width=1.3mm]}] (6.55,2.15) -- (10.95,2.15);
\node[anchor=west,inner sep=0pt] at (11.02,2.15) {$B$};
\foreach \x/\lab in {6.68/start,8.7/half,10.2/late}{
  \draw[tbRed,line width=.9pt] (\x,2.02) -- (\x,2.8);
  \node[anchor=south,inner sep=1pt,text=tbRed] at (\x,2.79) {\lab};}
\node[card] (f) at (7.05,1.42) {\textsc{Fixed}};
\node[card] (ig) at (8.3,1.42) {\textsc{IG}};
\node[card] (voi) at (9.4,1.42) {\textsc{VoI}};
\draw[thin] (voi.east) -- (10.35,1.42);
\node[anchor=west,inner sep=0pt] at (10.42,1.42) {$S$};
\node[anchor=west,inner sep=0pt] at (6.38,0.78) {user oracle: $a=\mathbf{1}[\,i^\star\!\in S\,]$};
\node[anchor=west,inner sep=0pt] at (6.38,0.33) {search: $\arg\max_k\, w_k\,h(n_k)$};
\node[inner sep=0pt] at (12.75,2.86) {$i^\star$};
\node[inner sep=0pt] at (13.75,2.86) {$p_{i^\star}$};
\node[inner sep=0pt] at (14.95,2.86) {start};
\node[inner sep=0pt] at (16.05,2.86) {late};
\draw[black!45,line width=.5pt] (12.35,2.66) -- (16.5,2.66);
\foreach \lab/\yy/\sa/\sb in {2017/2.38/1/0,2016/1.94/0/0,2015/1.5/1/1}{
  \node[inner sep=0pt] at (12.75,\yy) {\lab};
  \node[inner sep=0pt] at (13.75,\yy) {$1/3$};
  \ifnum\sa=1 \node[inner sep=0pt,text=tbInk] at (14.95,\yy) {\ding{51}}; \else \node[inner sep=0pt,text=black!40] at (14.95,\yy) {\ding{55}};\fi
  \ifnum\sb=1 \node[inner sep=0pt,text=tbInk] at (16.05,\yy) {\ding{51}}; \else \node[inner sep=0pt,text=black!40] at (16.05,\yy) {\ding{55}};\fi}
\draw[black!45,line width=.5pt] (12.35,1.24) -- (16.5,1.24);
\node[anchor=west,inner sep=0pt] at (12.4,0.96) {Succ};
\node[inner sep=0pt] at (14.95,0.96) {$2/3$};
\node[inner sep=0pt] at (16.05,0.96) {$1/3$};
\node[anchor=west,inner sep=0pt] at (12.4,0.36) {paired bootstrap over questions};
\draw[flow] (5.62,1.8) -- (6.18,1.8);
\draw[flow] (11.57,1.8) -- (12.13,1.8);
\end{tikzpicture}
\caption{\ours\ in three stages, shown on the question of Figure~\ref{fig:teaser}. (1) Each ambiguous question yields readings with a shared prior $\bm{p}$, and BM25 over real snippets records on which result page the evidence for each reading appears. (2) Policies share the budget $B$ and the search rule and differ in when they ask and which subset $S$ they ask about. (3) Every hidden intent $i^\star$ is enumerated with its prior weight.}
\Description{Three panels. Episode construction from an ambiguous question, readings, a prior and a snippet corpus. Budgeted policies with three question times and three question rules. Exact evaluation that enumerates hidden intents and reports intent accuracy, coverage and success.}
\label{fig:method}
\end{figure*}
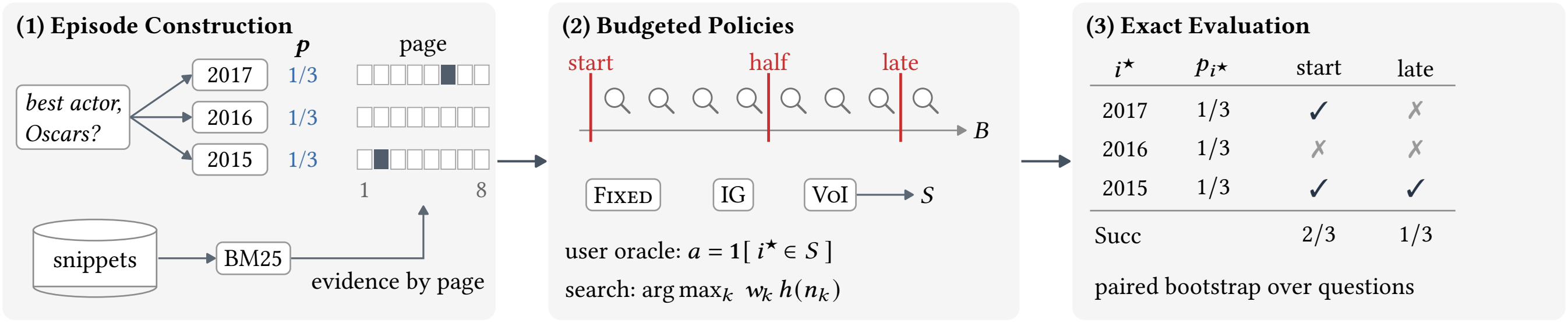

\section{Related Work}
\noindent\textbf{Clarification in Search and Question Answering.} Conversational search lets a system take the initiative and ask the user for missing information~\cite{radlinski2017theoretical,zamani2023conversational,zhang2018towards,christakopoulou2016towards,azzopardi2018conceptualizing}. Clarifying questions have been studied as question retrieval and selection~\cite{aliannejadi2019asking,aliannejadi2021building,rao2018learning}, question generation~\cite{zamani2020generating,white2021open,lee2023asking}, large-scale click data~\cite{zamani2020mimics}, refinement by reinforcement learning~\cite{hu2020interactive}, simulated and real user response~\cite{sekulic2022evaluating,zou2023users}, and the decision of whether to ask at all~\cite{wang2021controlling,kuhn2022clam,zhang2025clarify}. Ambiguity itself is documented by question sets with annotated readings~\cite{min2020ambigqa,stelmakh2022asqa} built on real search queries~\cite{kwiatkowski2019natural}, and it can be handled without a question by answering every reading~\cite{kim2023tree} or by diversifying the ranked results over the possible intents~\cite{agrawal2009diversifying,santos2010exploiting,clarke2008novelty}. A review that leaves the product version unstated creates a related ambiguity for shopping assistants~\cite{own_scope}. Though impressive, most of these studies treat the question as a turn in a dialogue and do not charge it against a retrieval budget.

\noindent\textbf{Clarification with Language Models.} Language models often answer an ambiguous request without asking~\cite{zhang2024clamber,deng2023prompting}. They can be trained to ask from simulated conversations or from the expected outcome of future turns~\cite{andukuri2024stargate,zhang2025modeling}, prompted to elicit preferences~\cite{li2025eliciting}, or guided by the information that an answer is expected to bring~\cite{hu2024uncertainty,kobalczyk2025active}. Agents that act for a user face the same decision before and during execution~\cite{qian2024tell,zhang2024ask}. Uncertainty also drives automatic decisions outside dialogue, as when interaction detectors use prediction variance as a confidence threshold~\cite{own_uahoi}. Our question rules follow the same information-based criteria, and we vary when the question is asked.

\noindent\textbf{Interactive Deep Search Agents.} Agents interleave reasoning with retrieval~\cite{lewis2020retrieval,yao2023react,press2023measuring,trivedi2023interleaving}, decide when to retrieve~\cite{jiang2023active,asai2024selfrag,jeong2024adaptive}, and learn to search over many steps~\cite{jin2025searchr1,li2025searcho1,li2025webthinker,zheng2025deepresearcher}, with success measured on questions whose evidence is hard to find~\cite{wei2025browsecomp}. Companion studies of search agents measure how often their queries coincide and reach the same sources~\cite{own_collide}, in which order to call checking tools~\cite{own_order} and how some sites treat a declared agent differently from a browser~\cite{own_cloak}. Benchmarks for search agents now include ambiguous or underspecified requests and measure whether language models detect the ambiguity, ask useful questions and use the answers~\cite{deng2025interactcomp,tao2026discobench,feng2026idrbench,huang2026clarify,park2026march}, typically with a simulated user. These evaluations compare models and prompting strategies end to end. Closer to our question, Gulati et al.~\cite{gulati2026ask} inject ground-truth clarifications at controlled points of long-horizon agent trajectories and find that their value depends on the kind of missing information, and Wang et al.~\cite{wang2026should} model the choice between asking a human and searching for a missing detail as a dynamic program under limited human attention. \ours\ studies the placement of a question along a fixed search budget, where exploration could inform the question, and removes the language model so that the effect of timing can be computed exactly on real retrieval data.

\noindent\textbf{Value of Information and Search Budgets.} Information value theory prices an observation by the decision it improves~\cite{howard1966information,lindley1956measure}, and the same principle governs when to stop searching among alternatives~\cite{weitzman1979optimal}, when to keep computing~\cite{russell1991principles} and when an interface should interrupt its user~\cite{horvitz1999principles}. Economic models describe how searchers trade queries against assessments~\cite{azzopardi2011economics,azzopardi2014modelling}, and strategies that request feedback before or after presenting results have been compared by their costs and benefits in conversational search, where clarifications work better when asked first~\cite{aliannejadi2021analysing}. For agents, explicit tool-call budgets change how search should be planned~\cite{zhang2026budget}, and a memory with a limited recheck budget has to decide which stored fact to verify~\cite{own_expiry}. Such effects are visible only when a protocol changes one factor at a time, a requirement also raised for evaluation-awareness tests~\cite{own_cue} and shutdown evaluations~\cite{own_shut}. \ours\ applies this principle to one clarifying question and holds the budget, the prior and the search rule fixed.

\section{Method}
\ours\ has three stages (Figure~\ref{fig:method}): episode construction (\S\ref{sec:episodes}), budgeted policies (\S\ref{sec:policies}) and exact evaluation (\S\ref{sec:eval}).

\subsection{Preliminary}
\noindent\textbf{Problem Statement.} An episode is an ambiguous question $q$ with $K$ readings $q_1,\dots,q_K$, each with a set of gold answers, and a prior $\bm{p}$ over readings that the agent and the user share. The user's intent $i^\star\sim\bm{p}$ is hidden. The agent may issue $B$ searches and ask one yes/no question, and it finally commits to a reading $\hat{\imath}$ with its retrieved evidence. A search names a reading $k$ and returns the next page of five results for the query $q_k$, the annotator-written rewrite of the reading, so the agent is idealized and does not have to formulate queries. The flag $e_k$ is set once any retrieved snippet contains a gold answer of reading $k$, which models an ideal reader and lets a search for one reading surface evidence for another. The agent keeps posterior weights $\bm{w}$, initialized to $\bm{p}$, and success requires the right reading together with its evidence:
\begin{equation}
\mathrm{Succ}=\mathop{\mathbb{E}}_{i^\star\sim\bm{p}}\big[\,\mathbf{1}[\hat{\imath}=i^\star]\; e_{i^\star}\big].
\label{eq:succ}
\end{equation}
We also report intent accuracy $\mathbb{E}\,\mathbf{1}[\hat{\imath}=i^\star]$ and coverage $\mathbb{E}\,e_{i^\star}$.

\subsection{Episode Construction}
\label{sec:episodes}
Questions come from the development set of AmbigNQ~\cite{min2020ambigqa}. We keep questions whose first multi-answer annotation has two to six readings with non-empty answers, which gives 1,121 questions, and split them by a hash of the question identifier into \nNValid\ validation and \nNTest\ test questions. The corpus is the set of \nNDocs\ distinct title and snippet pairs that the AmbigNQ annotators received from a web search engine, pooled over the training and development sets, so it also contains results retrieved for the test questions themselves. It is ranked with BM25~\cite{robertson2009probabilistic} with common default parameters ($k_1{=}0.9$, $b{=}0.4$) that are not tuned. For every reading we precompute eight result pages and mark the pages on which answer strings of each reading occur after normalization~\cite{karpukhin2020dense}. The test questions have \nMeanK\ readings on average (\nNKTwo\ with two, \nNKThree\ with three and \nNKFour\ with four or more) and \nNReadings\ readings in total. Evidence is scarce in this corpus. The query of a reading surfaces its own evidence on the first page for \nEvOnePage\% of the test readings and within eight pages for \nEvEightPages\%, which bounds every policy and makes the budget matter. Each query is truncated to its top 40 results, and a reading without evidence there counts as a failure under every policy. The validation questions serve one purpose: they estimate the hazard $h(n)$ that the query of a reading first surfaces its own evidence on page $n$, with $h(0){=}\nHazardOne$ and $h(1){=}\nHazardTwo$.

\subsection{Budgeted Policies}
\label{sec:policies}
\noindent\textbf{Shared Search Rule.} Every policy spends searches with the same myopic rule,
\begin{equation}
k_t=\mathop{\arg\max}_{k:\,e_k=0}\; w_k\,h(n_k),
\label{eq:search}
\end{equation}
where $n_k$ is the number of pages already read for reading $k$. Searching stops early when every reading with positive weight has evidence or has exhausted its eight pages. The agent commits to the reading with the largest weight among those with evidence, and to the largest weight overall when none has evidence.

\noindent\textbf{Question Rules.} A question names a subset $S$ of readings, and the user oracle answers $a=\mathbf{1}[i^\star\in S]$. \textsc{Fixed} asks about the single most probable reading. \textsc{IG} maximizes the information gain of the answer, and \textsc{VoI} maximizes the expected value of the decision that follows it:
\begin{equation}
\begin{aligned}
S^{\mathrm{IG}}&=\mathop{\arg\max}_{S}\; H_b\big(\,\textstyle\sum_{k\in S} w_k\big),\\
S^{\mathrm{VoI}}&=\mathop{\arg\max}_{S}\; \textstyle\sum_{a} P(a)\,\max_k\, w^{a}_k\,\rho_k(r),
\end{aligned}
\label{eq:question}
\end{equation}
where $H_b$ is the binary entropy, $\bm{w}^{a}$ is the normalized posterior after answer $a$, $r$ is the number of searches left, and $\rho_k(r)$ equals 1 if $e_k=1$ and $1-\prod_{t<r}\big(1-h(n_k+t)\big)$ otherwise. \textsc{VoI} is the only rule that uses what earlier searches revealed. The \textit{foresight bound} replaces $\rho_k$ with the true indicator that the query of reading $k$ surfaces evidence within $r$ searches, which no deployable agent knows.

\noindent\textbf{Timing.} With $B'$ searches available, the question is asked at the \textit{start} (before any search), at \textit{half} (after $\lfloor B'/2\rfloor$ searches) or \textit{late} (after $B'-1$ searches), and earlier if no useful search remains. The question is free ($B'{=}B$) in the main setting and costs one search ($B'{=}B{-}1$) in a sensitivity setting. Two references complete the comparison: no question, and an \textit{intent oracle} that knows $i^\star$.

\subsection{Exact Evaluation}
\label{sec:eval}
For each question we enumerate all $K$ intents and both answers and weight every trajectory by its probability, so each metric is an exact expectation per question and the only randomness is the resampling of questions. We report means over the test questions with 95\% intervals from 2,000 paired bootstrap resamples, in which the statistical unit is the question. Differences between two policies are paired within questions, and an interval that contains zero is reported as inconclusive. Sensitivity settings replace the uniform prior with a Zipf prior over annotation order, charge the question one search, or flip the oracle's answer with probability 0.1, in which case the agent applies Bayes' rule with the known flip rate. For the question of Figure~\ref{fig:teaser} and eight searches, the start question succeeds for two of the three intents and the late question for one (Figure~\ref{fig:method}). No language model, live web access or human answerer is involved. Every policy is a deterministic rule, the whole study runs on a CPU in a few minutes, and code, full implementation and per-question results will be released.

\begin{table}[t]
\caption{Test results with a uniform prior and a free question. Success is given for four budgets $B$, and intent accuracy, coverage and searches used for $B{=}4$. Gray rows are references that no agent can deploy.}
\label{tab:main}
\centering\footnotesize\setlength{\tabcolsep}{3.2pt}
\begin{tabular}{@{}lccccccc@{}}
\toprule
 & \multicolumn{4}{c}{Success\,$\uparrow$} & \multicolumn{3}{c}{$B{=}4$}\\
\cmidrule(lr){2-5}\cmidrule(l){6-8}
Policy & $B{=}1$ & 2 & 4 & 8 & Intent & Cover. & Used\\
\midrule
No question & 0.234 & 0.260 & 0.283 & 0.303 & 0.389 & 0.471 & 3.51 \\
\midrule
\textsc{Fixed}, start & 0.336 & 0.393 & 0.446 & 0.477 & 0.779 & 0.502 & 2.93 \\
\textsc{IG}, start & 0.336 & 0.394 & 0.443 & 0.476 & 0.779 & 0.501 & 2.94 \\
\oursrow \textsc{VoI}, start & 0.336 & 0.393 & 0.446 & 0.477 & 0.779 & 0.502 & 2.93 \\
\midrule
\textsc{VoI}, half & 0.336 & 0.376 & 0.434 & 0.477 & 0.779 & 0.481 & 3.16 \\
\textsc{VoI}, late & 0.336 & 0.376 & 0.429 & 0.471 & 0.779 & 0.475 & 3.34 \\
\textsc{IG}, late & 0.336 & 0.375 & 0.424 & 0.465 & 0.779 & 0.477 & 3.35 \\
\midrule
\gc{Foresight bound} & \gc{0.341} & \gc{0.402} & \gc{0.455} & \gc{0.485} & \gc{0.779} & \gc{0.503} & \gc{2.92} \\
\gc{Intent oracle} & \gc{0.381} & \gc{0.456} & \gc{0.520} & \gc{0.558} & \gc{1.000} & \gc{0.520} & \gc{2.67} \\
 
\bottomrule
\end{tabular}
\end{table}

\section{Experiments}
\subsection{Effect of Clarification}
Table~\ref{tab:main} shows that one yes/no question is worth more than any amount of additional search in the tested range. Without a question, success grows from \nSuccNoneOne\ to \nSuccNoneEight\ as the budget grows from one to eight searches. A question at the start reaches \nSuccStartOne\ with a single search and \nSuccStartFour\ with four, a paired gain of \nDStartVsNoneFour\ over no question at $B{=}4$ (95\% interval \nDStartVsNoneFourCI). The asking agent also stops earlier and uses \nSrchStartFour\ of its four searches where the agent without a question uses \nSrchNoneFour. The intent oracle reaches \nSuccOracleFour, so one binary answer closes about two thirds of the gap between no question and full knowledge of the intent, and the remainder belongs to questions with three or more readings.

\subsection{Effect of Timing}\label{sec:timing}
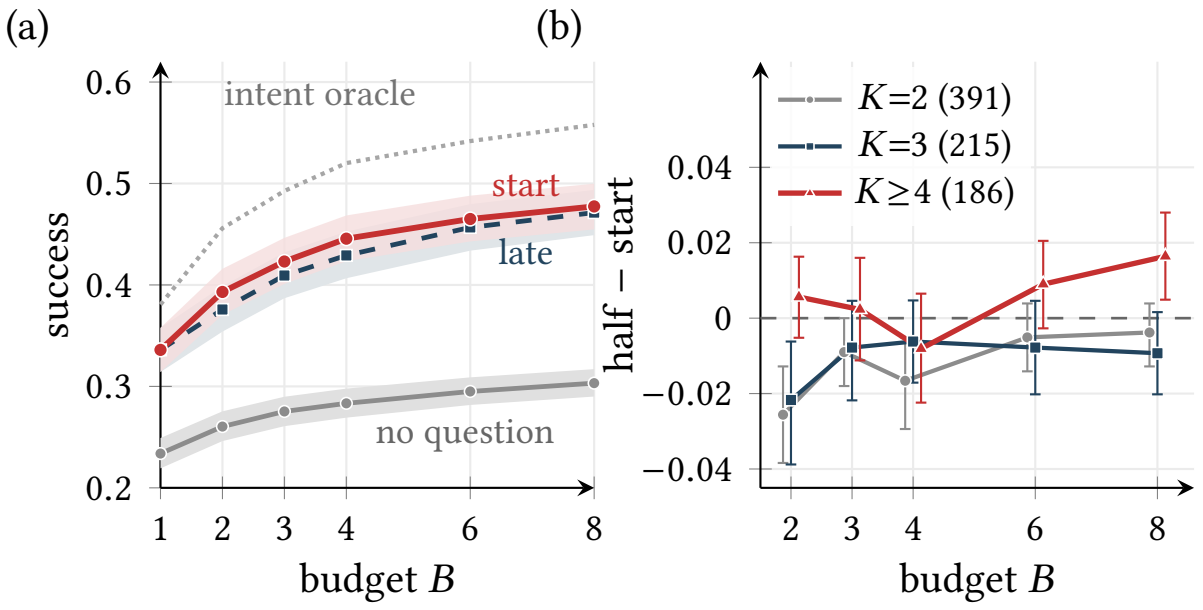
\begin{figure}[t]
\centering
\begin{tikzpicture}
\begin{axis}[name=A,width=4.45cm,height=4.4cm,xlabel={budget $B$},ylabel={success},
  xtick={1,2,3,4,6,8},ymin=0.2,ymax=0.62,ytick={0.2,0.3,0.4,0.5,0.6},
  tick label style={font=\footnotesize},label style={font=\small},
  axis lines=left,grid=major,grid style={black!8},clip=false,ylabel shift=-3pt,xlabel shift=-2pt]
\addplot[name path=nlo,draw=none,forget plot] table[x=B,y=none_lo]{gen/succ_ci_vs_B.dat};
\addplot[name path=nhi,draw=none,forget plot] table[x=B,y=none_hi]{gen/succ_ci_vs_B.dat};
\addplot[black!12,forget plot] fill between[of=nlo and nhi];
\addplot[name path=llo,draw=none,forget plot] table[x=B,y=late_lo]{gen/succ_ci_vs_B.dat};
\addplot[name path=lhi,draw=none,forget plot] table[x=B,y=late_hi]{gen/succ_ci_vs_B.dat};
\addplot[tbDark!14,forget plot] fill between[of=llo and lhi];
\addplot[name path=slo,draw=none,forget plot] table[x=B,y=start_lo]{gen/succ_ci_vs_B.dat};
\addplot[name path=shi,draw=none,forget plot] table[x=B,y=start_hi]{gen/succ_ci_vs_B.dat};
\addplot[tbRed!16,fill opacity=.8,forget plot] fill between[of=slo and shi];
\addplot[black!45,line width=.9pt,mark=*,mark size=1.1pt,mark options={draw=white,line width=.3pt}] table[x=B,y=none]{gen/succ_vs_B.dat};
\addplot[tbDark,line width=.9pt,dashed,mark=square*,mark size=1.1pt,mark options={solid,draw=white,line width=.3pt}] table[x=B,y=late]{gen/succ_vs_B.dat};
\addplot[tbRed,line width=1.1pt,mark=*,mark size=1.3pt,mark options={draw=white,line width=.3pt}] table[x=B,y=start]{gen/succ_vs_B.dat};
\addplot[black!35,line width=.8pt,densely dotted] table[x=B,y=oracle]{gen/succ_vs_B.dat};
\node[anchor=west,font=\footnotesize,text=black!60] at (axis cs:4.2,0.252) {no question};
\node[anchor=south,font=\footnotesize,text=tbRed,inner sep=1.5pt] at (axis cs:6.9,0.478) {start};
\node[anchor=north,font=\footnotesize,text=tbDark,inner sep=1.5pt] at (axis cs:6.9,0.455) {late};
\node[anchor=east,font=\footnotesize,text=black!55] at (axis cs:5.4,0.59) {intent oracle};
\node[anchor=south west,font=\small,inner sep=0pt] at (rel axis cs:-0.36,1.03) {(a)};
\end{axis}
\begin{axis}[at={(A.east)},anchor=west,xshift=1.1cm,width=4.45cm,height=4.4cm,xlabel={budget $B$},ylabel={half $-$ start},
  xtick={2,3,4,6,8},xmin=1.5,xmax=8.6,ymin=-0.045,ymax=0.068,ytick={-0.04,-0.02,0,0.02,0.04},
  yticklabel style={/pgf/number format/fixed,/pgf/number format/precision=2},scaled y ticks=false,
  tick label style={font=\footnotesize},label style={font=\small},
  axis lines=left,grid=major,grid style={black!8},clip=false,ylabel shift=-5pt,xlabel shift=-2pt,
  legend columns=1,legend style={at={(0.02,0.99)},anchor=north west,draw=none,fill=white,fill opacity=.85,text opacity=1,font=\footnotesize,inner sep=1pt,row sep=-1.5pt},legend image post style={scale=0.7}]
\addplot[black!60,dashed,line width=.5pt,forget plot] coordinates {(1.5,0) (8.6,0)};
\addplot[black!45,line width=.8pt,mark=*,mark size=1.1pt,mark options={draw=white,line width=.3pt},error bars/.cd,y dir=both,y explicit,error bar style={line width=.4pt},error mark options={rotate=90,mark size=1pt}]
  table[x expr=\thisrow{B}-0.13,y=diff,y error minus=lo,y error plus=hi]{gen/gap_k2.dat};
\addlegendentry{$K{=}2$ (391)}
\addplot[tbDark,line width=.8pt,mark=square*,mark size=1.1pt,mark options={draw=white,line width=.3pt},error bars/.cd,y dir=both,y explicit,error bar style={line width=.4pt},error mark options={rotate=90,mark size=1pt}]
  table[x=B,y=diff,y error minus=lo,y error plus=hi]{gen/gap_k3.dat};
\addlegendentry{$K{=}3$ (215)}
\addplot[tbRed,line width=1pt,mark=triangle*,mark size=1.5pt,mark options={draw=white,line width=.3pt},error bars/.cd,y dir=both,y explicit,error bar style={line width=.4pt},error mark options={rotate=90,mark size=1pt}]
  table[x expr=\thisrow{B}+0.13,y=diff,y error minus=lo,y error plus=hi]{gen/gap_k4.dat};
\addlegendentry{$K{\geq}4$ (186)}
\node[anchor=south west,font=\small,inner sep=0pt] at (rel axis cs:-0.52,1.03) {(b)};
\end{axis}
\end{tikzpicture}
\caption{Timing across budgets on the \nNTest\ test questions (unit: question). (a) Success of \textsc{VoI} asked at the start and late, with the two references and marginal 95\% bootstrap bands. Paired start$-$late intervals are in Section~\ref{sec:timing}. (b) Paired difference in success between asking at half and at the start, by number of readings $K$ (questions in parentheses), with 95\% paired bootstrap intervals.}
\Description{Left: success against budget for no question, a late question, a start question and the intent oracle. Right: paired success difference between half and start timing against budget for questions with two, three, and four or more readings.}
\label{fig:results}
\end{figure}

Delaying the question lowers mean success at every budget from two to six searches. At $B{=}4$, \textsc{VoI} drops from \nSuccStartFour\ at the start to \nSuccHalfFour\ at half and \nSuccLateFour\ late, and the paired loss of the late question is \nDStartVsLateFour\ (\nDStartVsLateFourCI). The loss shrinks as the budget grows. At $B{=}8$ it is \nDStartVsLateEight\ with an interval of \nDStartVsLateEightCI\ that contains zero, so the two timings cannot be distinguished there and we do not claim that they are equivalent. The effect is also concentrated in a minority of questions. At $B{=}4$ the two timings have identical expected success on \nFracTieFour\% of the test questions, the start question is better on \nFracStartBetterFour\% and the late question on \nFracLateBetterFour\%. Figure~\ref{fig:results}(a) shows the two curves approaching each other while both stay far above the curve without a question.

\subsection{Mechanism Analysis}
The intent column of Table~\ref{tab:main} explains the loss. Under a uniform prior, a truthful yes/no answer about any subset $S$ leaves a uniform posterior on one side of the split, so the committed reading is correct with probability
\begin{equation}
P(\hat{\imath}=i^\star)=\frac{|S|}{K}\cdot\frac{1}{|S|}+\frac{K-|S|}{K}\cdot\frac{1}{K-|S|}=\frac{2}{K},
\label{eq:invariance}
\end{equation}
whatever the subset and whenever the question is asked. Intent accuracy is \nIntStartFour\ for every asking policy and \nIntNoneFour\ without a question. The entire effect of timing therefore sits in coverage, which falls from \nCovStartFour\ to \nCovLateFour\ at $B{=}4$ because exploratory searches go to readings that the answer later rules out. The foresight bound measures the most that exploration could return. An agent that knows in advance which readings are answerable gains \nDForeVsStartFour\ over the start question at $B{=}4$ and at most \nForeMax\ at any budget, less than the \nDStartVsLateFour\ that a late question costs. For questions with two readings the bound is exactly zero, since both possible questions are equivalent. A related limit appears when agents simulate the outcome of an action, which mostly restates what they already believe~\cite{own_selfsim}.

\noindent\textbf{Search Cost.} An early answer also saves searches, because the shared rule stops once the readings that remain possible have evidence. At $B{=}8$ the start question uses \nSrchStartEight\ searches on average, the late question \nSrchLateEight, and the agent without a question \nSrchNoneEight. A late question therefore pays twice: it reaches lower coverage and it spends more of the budget to get there.

\subsection{Number of Readings}
Figure~\ref{fig:results}(b) and Table~\ref{tab:byk} separate the test questions by $K$. With two readings (\nNKTwo\ questions) one answer settles the intent, the start question matches the intent oracle (\nKTwoStartFour\ at $B{=}4$), and the late question loses \nKTwoLateFour\ at $B{=}4$ (\nKTwoLateFourCI), because every earlier search on the other reading was wasted. With four or more readings (\nNKFour\ questions) one binary answer leaves several candidates, and the agent has to hedge after the question anyway. Here the half-time question reaches \nKFourHalfEightAbs\ against \nKFourStartEight\ for the start question at $B{=}8$, a paired gain of \nKFourHalfEight\ (\nKFourHalfEightCI), which is consistent with the larger foresight gain in this group (\nKFourForeEight). This subgroup analysis was run after the main comparison and is not corrected for multiple comparisons, so we report it as exploratory.

\begin{table}[t]
\caption{Sensitivity of the timing effect on the test questions. Success without a question and with \textsc{VoI} at the start and late, and the paired difference start $-$ late with its 95\% interval.}
\label{tab:sens}
\centering\footnotesize\setlength{\tabcolsep}{3pt}
\begin{tabular}{@{}lccccc@{}}
\toprule
Setting & $B$ & None & Start & Late & Start $-$ late\\
\midrule
Uniform prior, free question & 4 & 0.283 & 0.446 & 0.429 & +0.016 [+0.008, +0.025] \\
 & 8 & 0.303 & 0.477 & 0.471 & +0.006 [$-$0.001, +0.013] \\
\lightrule
Question costs one search & 4 & 0.283 & 0.423 & 0.409 & +0.014 [+0.006, +0.022] \\
 & 8 & 0.303 & 0.473 & 0.463 & +0.009 [+0.002, +0.017] \\
\lightrule
Zipf prior & 4 & 0.380 & 0.509 & 0.486 & +0.022 [+0.014, +0.032] \\
 & 8 & 0.412 & 0.547 & 0.536 & +0.010 [+0.003, +0.018] \\
\lightrule
10\% answer noise & 4 & 0.283 & 0.408 & 0.401 & +0.007 [+0.002, +0.013] \\
 & 8 & 0.303 & 0.441 & 0.439 & +0.003 [$-$0.002, +0.008] \\
 
\bottomrule
\end{tabular}
\end{table}

\begin{table}[t]
\caption{Test success by number of readings $K$ (question count in parentheses) for \textsc{VoI} at three timings, with a uniform prior and a free question. Gray columns are the two references.}
\label{tab:byk}
\centering\footnotesize\setlength{\tabcolsep}{3.4pt}
\begin{tabular}{@{}lccccccc@{}}
\toprule
Readings & $B$ & None & Start & Half & Late & \gc{Foresight} & \gc{Oracle}\\
\midrule
$K{=}2$ (391) & 4 & 0.368 & 0.552 & 0.536 & 0.531 & \gc{0.552} & \gc{0.552} \\
 & 8 & 0.390 & 0.586 & 0.582 & 0.575 & \gc{0.586} & \gc{0.586} \\
\lightrule
$K{=}3$ (215) & 4 & 0.236 & 0.397 & 0.391 & 0.381 & \gc{0.411} & \gc{0.507} \\
 & 8 & 0.256 & 0.436 & 0.426 & 0.423 & \gc{0.442} & \gc{0.557} \\
\lightrule
$K{\geq}4$ (186) & 4 & 0.160 & 0.277 & 0.269 & 0.271 & \gc{0.300} & \gc{0.467} \\
 & 8 & 0.176 & 0.298 & 0.314 & 0.308 & \gc{0.322} & \gc{0.500} \\
 
\bottomrule
\end{tabular}
\end{table}

\subsection{Question Selection and Sensitivity}
Selecting the question by information gain does not help. At the start, \textsc{IG} and \textsc{Fixed} differ by \nDIgVsFixedFour\ at $B{=}4$ with an interval of \nDIgVsFixedFourCI, and under a uniform prior \textsc{VoI} selects the same single-reading question as \textsc{Fixed} when it asks at the start. Selection matters slightly after exploration, where \textsc{VoI} exceeds \textsc{IG} by \nDVoiVsIgLateFour\ (\nDVoiVsIgLateFourCI) for late questions at $B{=}4$, because only \textsc{VoI} uses the answerability that the searches revealed. Table~\ref{tab:sens} repeats the timing comparison under three changes. When the question costs one search, asking still beats not asking from $B{=}2$ (\nCostStartTwo\ against \nSuccNoneTwo, a gain of \nCostStartVsNoneTwo, \nCostStartVsNoneTwoCI), and with a single unit of budget the question leaves no search and success is zero against \nCostNoneOne. A Zipf prior raises all policies and keeps the ordering. Under both changes the loss of a late question remains detectable at $B{=}8$ (+0.009 and +0.010), so the inconclusive result of the main setting is specific to it. With 10\% answer noise the loss at $B{=}4$ is smaller and at $B{=}8$ it is inconclusive, since its interval contains zero.

\subsection{Implications for Agent Design}
Three practical readings follow, each limited to the conditions tested here. First, when a request has two or three plausible readings and the budget is a handful of searches, the question belongs before the first search, and its wording matters less than its position. Second, exploring before asking is justified only when it can change what is asked, which requires many readings, enough budget to hedge afterwards and a selection rule that uses answerability, as \textsc{VoI} does. Third, a question that costs one search still beats no question at every tested budget of two or more, so charging the interaction against the budget does not change the recommendation. Whether language-model agents, which must also discover the readings and phrase the question, follow the same pattern is an empirical question that \ours\ does not answer.

\section{Conclusion}
We isolated the timing of a clarifying question under a fixed search budget. In our setting a question before the first search is the better default for small budgets, because exploration can inform the question only about answerability and this information is worth less than the searches it consumes. The advantage is not universal. With a free question and a uniform prior it becomes undetectable at eight searches, and it reverses for questions with many readings. Two analyses were added after a first evaluation run: the foresight bound, and the subgroup by number of readings, which has no correction for multiple comparisons. After the results were frozen, a bug in the commit rule was fixed and the whole evaluation was rerun, which changed only intent accuracy. \textit{Limitations.} The answerer is a preset oracle and not a human, readings, their prior and their annotator-written queries are given to the agent, evidence is detected by answer-string match in short snippets ranked by BM25, and the search rule is myopic. The corpus is a static pool of the snippets that annotators retrieved, including for the test questions, so evidence is probably easier to find than on the live web, and no live search is performed. The shared prior is the assumption that makes search uninformative about the intent. If a corpus reflects how popular each reading is among users and the agent starts from a different prior, exploration could also update that prior, and we do not test this case. Measuring the prior of a model separately from what it reads, as has been done for shopping agents~\cite{own_prior}, would be a starting point. All numbers come from one dataset, one corpus and one retriever. Transfer to another domain is a problem of its own, which domain adaptation studies in vision address directly~\cite{own_pipa,own_pipapp,own_depth}. The study therefore characterizes a decision problem on real retrieval data and does not measure the ability of language models to detect ambiguity or to phrase questions, and answers of reasoning models can change when a problem is only reworded~\cite{own_perturb}. Extending \ours\ to generated readings, learned search policies and recorded human answers is a natural next step.

\smallskip\noindent\textbf{Generative AI Usage.} Claude (Anthropic) was used to write and run the experiment code on a CPU, analyze the frozen results, draft and revise the text, draw the figures and check the references. \mbox{OpenAI} Codex coordinated revisions, transferred the available records and checked submission materials. No generative model is part of the studied system, and every reported number is produced by scripts from the frozen result files.

\bibliographystyle{ACM-Reference-Format}
\bibliography{refs}


\begin{thebibliography}{83}


\ifx \showCODEN    \undefined \def \showCODEN     #1{\unskip}     \fi
\ifx \showDOI      \undefined \def \showDOI       #1{#1}\fi
\ifx \showISBNx    \undefined \def \showISBNx     #1{\unskip}     \fi
\ifx \showISBNxiii \undefined \def \showISBNxiii  #1{\unskip}     \fi
\ifx \showISSN     \undefined \def \showISSN      #1{\unskip}     \fi
\ifx \showLCCN     \undefined \def \showLCCN      #1{\unskip}     \fi
\ifx \shownote     \undefined \def \shownote      #1{#1}          \fi
\ifx \showarticletitle \undefined \def \showarticletitle #1{#1}   \fi
\ifx \showURL      \undefined \def \showURL       {\relax}        \fi
\providecommand\bibfield[2]{#2}
\providecommand\bibinfo[2]{#2}
\providecommand\natexlab[1]{#1}
\providecommand\showeprint[2][]{arXiv:#2}

\bibitem[Agrawal et~al\mbox{.}(2009)]%
        {agrawal2009diversifying}
\bibfield{author}{\bibinfo{person}{Rakesh Agrawal}, \bibinfo{person}{Sreenivas
  Gollapudi}, \bibinfo{person}{Alan Halverson}, {and} \bibinfo{person}{Samuel
  Ieong}.} \bibinfo{year}{2009}\natexlab{}.
\newblock \showarticletitle{Diversifying search results}. In
  \bibinfo{booktitle}{\emph{WSDM}}. \bibinfo{pages}{5--14}.
\newblock


\bibitem[Aliannejadi et~al\mbox{.}(2021a)]%
        {aliannejadi2021analysing}
\bibfield{author}{\bibinfo{person}{Mohammad Aliannejadi}, \bibinfo{person}{Leif
  Azzopardi}, \bibinfo{person}{Hamed Zamani}, \bibinfo{person}{Evangelos
  Kanoulas}, \bibinfo{person}{Paul Thomas}, {and} \bibinfo{person}{Nick
  Craswell}.} \bibinfo{year}{2021}\natexlab{a}.
\newblock \showarticletitle{Analysing Mixed Initiatives and Search Strategies
  during Conversational Search}. In \bibinfo{booktitle}{\emph{CIKM}}.
  \bibinfo{pages}{16--26}.
\newblock


\bibitem[Aliannejadi et~al\mbox{.}(2021b)]%
        {aliannejadi2021building}
\bibfield{author}{\bibinfo{person}{Mohammad Aliannejadi},
  \bibinfo{person}{Julia Kiseleva}, \bibinfo{person}{Aleksandr Chuklin},
  \bibinfo{person}{Jeff Dalton}, {and} \bibinfo{person}{Mikhail Burtsev}.}
  \bibinfo{year}{2021}\natexlab{b}.
\newblock \showarticletitle{Building and Evaluating Open-Domain Dialogue
  Corpora with Clarifying Questions}. In \bibinfo{booktitle}{\emph{EMNLP}}.
\newblock


\bibitem[Aliannejadi et~al\mbox{.}(2019)]%
        {aliannejadi2019asking}
\bibfield{author}{\bibinfo{person}{Mohammad Aliannejadi},
  \bibinfo{person}{Hamed Zamani}, \bibinfo{person}{Fabio Crestani}, {and}
  \bibinfo{person}{W.~Bruce Croft}.} \bibinfo{year}{2019}\natexlab{}.
\newblock \showarticletitle{Asking Clarifying Questions in Open-Domain
  Information-Seeking Conversations}. In \bibinfo{booktitle}{\emph{SIGIR}}.
\newblock


\bibitem[Andukuri et~al\mbox{.}(2024)]%
        {andukuri2024stargate}
\bibfield{author}{\bibinfo{person}{Chinmaya Andukuri},
  \bibinfo{person}{Jan-Philipp Fr{\"a}nken}, \bibinfo{person}{Tobias
  Gerstenberg}, {and} \bibinfo{person}{Noah Goodman}.}
  \bibinfo{year}{2024}\natexlab{}.
\newblock \showarticletitle{{STaR-GATE}: Teaching Language Models to Ask
  Clarifying Questions}. In \bibinfo{booktitle}{\emph{COLM}}.
\newblock


\bibitem[Asai et~al\mbox{.}(2024)]%
        {asai2024selfrag}
\bibfield{author}{\bibinfo{person}{Akari Asai}, \bibinfo{person}{Zeqiu Wu},
  \bibinfo{person}{Yizhong Wang}, \bibinfo{person}{Avirup Sil}, {and}
  \bibinfo{person}{Hannaneh Hajishirzi}.} \bibinfo{year}{2024}\natexlab{}.
\newblock \showarticletitle{{Self-RAG}: Learning to Retrieve, Generate, and
  Critique through Self-Reflection}. In \bibinfo{booktitle}{\emph{ICLR}}.
\newblock


\bibitem[Azzopardi(2011)]%
        {azzopardi2011economics}
\bibfield{author}{\bibinfo{person}{Leif Azzopardi}.}
  \bibinfo{year}{2011}\natexlab{}.
\newblock \showarticletitle{The economics in interactive information
  retrieval}. In \bibinfo{booktitle}{\emph{SIGIR}}. \bibinfo{pages}{15--24}.
\newblock


\bibitem[Azzopardi(2014)]%
        {azzopardi2014modelling}
\bibfield{author}{\bibinfo{person}{Leif Azzopardi}.}
  \bibinfo{year}{2014}\natexlab{}.
\newblock \showarticletitle{Modelling interaction with economic models of
  search}. In \bibinfo{booktitle}{\emph{SIGIR}}. \bibinfo{pages}{3--12}.
\newblock


\bibitem[Azzopardi et~al\mbox{.}(2018)]%
        {azzopardi2018conceptualizing}
\bibfield{author}{\bibinfo{person}{Leif Azzopardi}, \bibinfo{person}{Mateusz
  Dubiel}, \bibinfo{person}{Martin Halvey}, {and} \bibinfo{person}{Jeffery
  Dalton}.} \bibinfo{year}{2018}\natexlab{}.
\newblock \showarticletitle{Conceptualizing Agent-Human Interactions during the
  Conversational Search Process}. In \bibinfo{booktitle}{\emph{The Second
  International Workshop on Conversational Approaches to Information
  Retrieval}}.
\newblock


\bibitem[Chen et~al\mbox{.}(2024a)]%
        {own_uahoi}
\bibfield{author}{\bibinfo{person}{Mu Chen}, \bibinfo{person}{Minghan Chen},
  {and} \bibinfo{person}{Yi Yang}.} \bibinfo{year}{2024}\natexlab{a}.
\newblock \showarticletitle{{UAHOI}: Uncertainty-aware Robust Interaction
  Learning for {HOI} Detection}.
\newblock \bibinfo{journal}{\emph{Computer Vision and Image Understanding}}
  \bibinfo{volume}{247} (\bibinfo{year}{2024}), \bibinfo{pages}{104091}.
\newblock


\bibitem[Chen and Chen(2026a)]%
        {own_selfsim}
\bibfield{author}{\bibinfo{person}{Mu Chen} {and} \bibinfo{person}{Zhimei
  Chen}.} \bibinfo{year}{2026}\natexlab{a}.
\newblock \showarticletitle{Self-Simulation as Knowledge Restatement in {LLM}
  Agents}.
\newblock \bibinfo{journal}{\emph{arXiv preprint arXiv:2611.38541}}
  (\bibinfo{year}{2026}).
\newblock


\bibitem[Chen et~al\mbox{.}(2026a)]%
        {own_cloak}
\bibfield{author}{\bibinfo{person}{Mu Chen}, \bibinfo{person}{Zhimei Chen},
  {and} \bibinfo{person}{Fakhri Karray}.} \bibinfo{year}{2026}\natexlab{a}.
\newblock \showarticletitle{Agent-Targeted Cloaking on the {Web}}.
\newblock \bibinfo{journal}{\emph{arXiv preprint arXiv:2611.38549}}
  (\bibinfo{year}{2026}).
\newblock


\bibitem[Chen et~al\mbox{.}(2024b)]%
        {own_pipapp}
\bibfield{author}{\bibinfo{person}{Mu Chen}, \bibinfo{person}{Zhedong Zheng},
  {and} \bibinfo{person}{Yi Yang}.} \bibinfo{year}{2024}\natexlab{b}.
\newblock \showarticletitle{{PiPa++}: Towards Unification of Domain Adaptive
  Semantic Segmentation via Self-supervised Learning}.
\newblock \bibinfo{journal}{\emph{arXiv preprint arXiv:2407.17101}}
  (\bibinfo{year}{2024}).
\newblock


\bibitem[Chen et~al\mbox{.}(2024c)]%
        {own_depth}
\bibfield{author}{\bibinfo{person}{Mu Chen}, \bibinfo{person}{Zhedong Zheng},
  {and} \bibinfo{person}{Yi Yang}.} \bibinfo{year}{2024}\natexlab{c}.
\newblock \showarticletitle{Transferring to Real-World Layouts: A Depth-aware
  Framework for Scene Adaptation}. In \bibinfo{booktitle}{\emph{Proceedings of
  the ACM International Conference on Multimedia (ACM MM)}}.
  \bibinfo{pages}{399--408}.
\newblock


\bibitem[Chen et~al\mbox{.}(2023)]%
        {own_pipa}
\bibfield{author}{\bibinfo{person}{Mu Chen}, \bibinfo{person}{Zhedong Zheng},
  \bibinfo{person}{Yi Yang}, {and} \bibinfo{person}{Tat-Seng Chua}.}
  \bibinfo{year}{2023}\natexlab{}.
\newblock \showarticletitle{{PiPa}: Pixel- and Patch-wise Self-supervised
  Learning for Domain Adaptative Semantic Segmentation}. In
  \bibinfo{booktitle}{\emph{Proceedings of the ACM International Conference on
  Multimedia (ACM MM)}}. \bibinfo{pages}{1905--1914}.
\newblock


\bibitem[Chen and Chen(2026b)]%
        {own_order}
\bibfield{author}{\bibinfo{person}{Zhimei Chen} {and} \bibinfo{person}{Mu
  Chen}.} \bibinfo{year}{2026}\natexlab{b}.
\newblock \bibinfo{title}{Diagnosing Tool-Call Ordering in {LLM} Agents as
  Query Optimization}.
\newblock
\newblock
\newblock
\shownote{Accepted at WSDM 2027 Management of Agentic Systems}.


\bibitem[Chen and Chen(2026c)]%
        {own_expiry}
\bibfield{author}{\bibinfo{person}{Zhimei Chen} {and} \bibinfo{person}{Mu
  Chen}.} \bibinfo{year}{2026}\natexlab{c}.
\newblock \bibinfo{title}{Expiry Scheduling for Agent Memory under Real-World
  Change}.
\newblock
\newblock
\newblock
\shownote{Accepted at WSDM 2027 Context4Agents}.


\bibitem[Chen and Chen(2026d)]%
        {own_cue}
\bibfield{author}{\bibinfo{person}{Zhimei Chen} {and} \bibinfo{person}{Mu
  Chen}.} \bibinfo{year}{2026}\natexlab{d}.
\newblock \bibinfo{title}{Oversight Cue Confounding in Evaluation-Awareness
  Testing}.
\newblock
\newblock
\newblock
\shownote{Accepted at AAAI 2027 ANTHROLOGOS}.


\bibitem[Chen and Chen(2026e)]%
        {own_collide}
\bibfield{author}{\bibinfo{person}{Zhimei Chen} {and} \bibinfo{person}{Mu
  Chen}.} \bibinfo{year}{2026}\natexlab{e}.
\newblock \bibinfo{title}{Query Collisions and Source Concentration in Agentic
  Search}.
\newblock
\newblock
\newblock
\shownote{Accepted at WSDM 2027 DeepSearch}.


\bibitem[Chen and Chen(2026f)]%
        {own_parity}
\bibfield{author}{\bibinfo{person}{Zhimei Chen} {and} \bibinfo{person}{Mu
  Chen}.} \bibinfo{year}{2026}\natexlab{f}.
\newblock \showarticletitle{Search-Budget Parity Auditing for {AutoResearch} in
  Recommender Systems}.
\newblock \bibinfo{journal}{\emph{arXiv preprint arXiv:2612.31572}}
  (\bibinfo{year}{2026}).
\newblock
\newblock
\shownote{Accepted at WSDM 2027 AutoR\textsuperscript{2}}.


\bibitem[Chen and Chen(2026g)]%
        {own_prior}
\bibfield{author}{\bibinfo{person}{Zhimei Chen} {and} \bibinfo{person}{Mu
  Chen}.} \bibinfo{year}{2026}\natexlab{g}.
\newblock \bibinfo{title}{Separating Prior from History in Personalized
  Shopping Agents}.
\newblock
\newblock
\newblock
\shownote{Accepted at WSDM 2027 LLM4ECommerce}.


\bibitem[Chen and Chen(2026h)]%
        {own_shut}
\bibfield{author}{\bibinfo{person}{Zhimei Chen} {and} \bibinfo{person}{Mu
  Chen}.} \bibinfo{year}{2026}\natexlab{h}.
\newblock \bibinfo{title}{Separating Termination from Interruption Cost in
  Shutdown Evaluations of Language Model Agents}.
\newblock
\newblock
\newblock
\shownote{Accepted at AAAI 2027 ANTHROLOGOS}.


\bibitem[Chen and Chen(2026i)]%
        {own_scope}
\bibfield{author}{\bibinfo{person}{Zhimei Chen} {and} \bibinfo{person}{Mu
  Chen}.} \bibinfo{year}{2026}\natexlab{i}.
\newblock \bibinfo{title}{Unstated Attribute Scope in Evaluating Evidence Use
  by {LLM} Shopping Assistants}.
\newblock
\newblock
\newblock
\shownote{Accepted at WSDM 2027 LLM4ECommerce}.


\bibitem[Chen et~al\mbox{.}(2026b)]%
        {own_perturb}
\bibfield{author}{\bibinfo{person}{Zhimei Chen}, \bibinfo{person}{Mu Chen},
  {and} \bibinfo{person}{Fakhri Karray}.} \bibinfo{year}{2026}\natexlab{b}.
\newblock \showarticletitle{A Problem-Level View of Perturbation Robustness
  Prediction in Reasoning Models}.
\newblock \bibinfo{journal}{\emph{arXiv preprint arXiv:2612.31614}}
  (\bibinfo{year}{2026}).
\newblock


\bibitem[Christakopoulou et~al\mbox{.}(2016)]%
        {christakopoulou2016towards}
\bibfield{author}{\bibinfo{person}{Konstantina Christakopoulou},
  \bibinfo{person}{Filip Radlinski}, {and} \bibinfo{person}{Katja Hofmann}.}
  \bibinfo{year}{2016}\natexlab{}.
\newblock \showarticletitle{Towards Conversational Recommender Systems}. In
  \bibinfo{booktitle}{\emph{KDD}}. \bibinfo{pages}{815--824}.
\newblock


\bibitem[Clarke et~al\mbox{.}(2008)]%
        {clarke2008novelty}
\bibfield{author}{\bibinfo{person}{Charles L.~A. Clarke},
  \bibinfo{person}{Maheedhar Kolla}, \bibinfo{person}{Gordon~V. Cormack},
  \bibinfo{person}{Olga Vechtomova}, \bibinfo{person}{Azin Ashkan},
  \bibinfo{person}{Stefan B{\"u}ttcher}, {and} \bibinfo{person}{Ian
  MacKinnon}.} \bibinfo{year}{2008}\natexlab{}.
\newblock \showarticletitle{Novelty and diversity in information retrieval
  evaluation}. In \bibinfo{booktitle}{\emph{SIGIR}}.
\newblock


\bibitem[Deng et~al\mbox{.}(2025)]%
        {deng2025interactcomp}
\bibfield{author}{\bibinfo{person}{Mingyi Deng}, \bibinfo{person}{Lijun Huang},
  \bibinfo{person}{Yani Fan}, \bibinfo{person}{Fanqi Kong},
  \bibinfo{person}{Jiayi Zhang}, \bibinfo{person}{Fashen Ren},
  \bibinfo{person}{Jinyi Bai}, \bibinfo{person}{Fuzhen Yang},
  \bibinfo{person}{Dayi Miao}, \bibinfo{person}{Zhaoyang Yu}, {et~al\mbox{.}}}
  \bibinfo{year}{2025}\natexlab{}.
\newblock \showarticletitle{{InteractComp}: Evaluating Search Agents With
  Ambiguous Queries}.
\newblock \bibinfo{journal}{\emph{arXiv preprint arXiv:2510.24668}}
  (\bibinfo{year}{2025}).
\newblock


\bibitem[Deng et~al\mbox{.}(2023)]%
        {deng2023prompting}
\bibfield{author}{\bibinfo{person}{Yang Deng}, \bibinfo{person}{Lizi Liao},
  \bibinfo{person}{Liang Chen}, \bibinfo{person}{Hongru Wang},
  \bibinfo{person}{Wenqiang Lei}, {and} \bibinfo{person}{Tat-Seng Chua}.}
  \bibinfo{year}{2023}\natexlab{}.
\newblock \showarticletitle{Prompting and Evaluating Large Language Models for
  Proactive Dialogues: Clarification, Target-guided, and Non-collaboration}. In
  \bibinfo{booktitle}{\emph{Findings of EMNLP}}. \bibinfo{pages}{10602--10621}.
\newblock


\bibitem[Feng et~al\mbox{.}(2026)]%
        {feng2026idrbench}
\bibfield{author}{\bibinfo{person}{Yingchaojie Feng}, \bibinfo{person}{Qiang
  Huang}, \bibinfo{person}{Xiaoya Xie}, \bibinfo{person}{Zhaorui Yang},
  \bibinfo{person}{Jun Yu}, \bibinfo{person}{Wei Chen}, {and}
  \bibinfo{person}{Anthony K.~H. Tung}.} \bibinfo{year}{2026}\natexlab{}.
\newblock \showarticletitle{{IDRBench}: Benchmarking the Interactive
  Capabilities of Deep Research Agents}.
\newblock \bibinfo{journal}{\emph{arXiv preprint arXiv:2601.06676}}
  (\bibinfo{year}{2026}).
\newblock


\bibitem[Gulati et~al\mbox{.}(2026)]%
        {gulati2026ask}
\bibfield{author}{\bibinfo{person}{Anmol Gulati}, \bibinfo{person}{Hariom
  Gupta}, \bibinfo{person}{Elias Lumer}, \bibinfo{person}{Sahil Sen}, {and}
  \bibinfo{person}{Vamse~Kumar Subbiah}.} \bibinfo{year}{2026}\natexlab{}.
\newblock \showarticletitle{Ask Early, Ask Late, Ask Right: When Does
  Clarification Timing Matter for Long-Horizon Agents?}. In
  \bibinfo{booktitle}{\emph{NeurIPS}}.
\newblock


\bibitem[Horvitz(1999)]%
        {horvitz1999principles}
\bibfield{author}{\bibinfo{person}{Eric Horvitz}.}
  \bibinfo{year}{1999}\natexlab{}.
\newblock \showarticletitle{Principles of mixed-initiative user interfaces}. In
  \bibinfo{booktitle}{\emph{CHI}}. \bibinfo{pages}{159--166}.
\newblock


\bibitem[Howard(1966)]%
        {howard1966information}
\bibfield{author}{\bibinfo{person}{Ronald~A. Howard}.}
  \bibinfo{year}{1966}\natexlab{}.
\newblock \showarticletitle{Information Value Theory}.
\newblock \bibinfo{journal}{\emph{IEEE Transactions on Systems Science and
  Cybernetics}} \bibinfo{volume}{2}, \bibinfo{number}{1}
  (\bibinfo{year}{1966}).
\newblock


\bibitem[Hu et~al\mbox{.}(2020)]%
        {hu2020interactive}
\bibfield{author}{\bibinfo{person}{Xiang Hu}, \bibinfo{person}{Zujie Wen},
  \bibinfo{person}{Yafang Wang}, \bibinfo{person}{Xiaolong Li}, {and}
  \bibinfo{person}{Gerard de Melo}.} \bibinfo{year}{2020}\natexlab{}.
\newblock \showarticletitle{Interactive Question Clarification in Dialogue via
  Reinforcement Learning}. In \bibinfo{booktitle}{\emph{COLING Industry
  Track}}. \bibinfo{pages}{78--89}.
\newblock


\bibitem[Hu et~al\mbox{.}(2024)]%
        {hu2024uncertainty}
\bibfield{author}{\bibinfo{person}{Zhiyuan Hu}, \bibinfo{person}{Chumin Liu},
  \bibinfo{person}{Xidong Feng}, \bibinfo{person}{Yilun Zhao},
  \bibinfo{person}{See-Kiong Ng}, \bibinfo{person}{Anh~Tuan Luu},
  \bibinfo{person}{Junxian He}, \bibinfo{person}{Pang~Wei Koh}, {and}
  \bibinfo{person}{Bryan Hooi}.} \bibinfo{year}{2024}\natexlab{}.
\newblock \showarticletitle{Uncertainty of Thoughts: Uncertainty-Aware Planning
  Enhances Information Seeking in {LLM}s}. In
  \bibinfo{booktitle}{\emph{NeurIPS}}.
\newblock


\bibitem[Huang et~al\mbox{.}(2026)]%
        {huang2026clarify}
\bibfield{author}{\bibinfo{person}{Deqiang Huang}, \bibinfo{person}{Jingbo
  Zhou}, \bibinfo{person}{Xinjiang Lu}, \bibinfo{person}{Tong Xu},
  \bibinfo{person}{Hua Wu}, {and} \bibinfo{person}{Enhong Chen}.}
  \bibinfo{year}{2026}\natexlab{}.
\newblock \showarticletitle{Clarify-Then-Search: A Clarification Benchmark for
  Deep Search with End-to-End Nugget Restoration}. In
  \bibinfo{booktitle}{\emph{KDD}}.
\newblock


\bibitem[Jeong et~al\mbox{.}(2024)]%
        {jeong2024adaptive}
\bibfield{author}{\bibinfo{person}{Soyeong Jeong}, \bibinfo{person}{Jinheon
  Baek}, \bibinfo{person}{Sukmin Cho}, \bibinfo{person}{Sung~Ju Hwang}, {and}
  \bibinfo{person}{Jong Park}.} \bibinfo{year}{2024}\natexlab{}.
\newblock \showarticletitle{{Adaptive-RAG}: Learning to Adapt
  Retrieval-Augmented Large Language Models through Question Complexity}. In
  \bibinfo{booktitle}{\emph{NAACL}}.
\newblock


\bibitem[Jiang et~al\mbox{.}(2023)]%
        {jiang2023active}
\bibfield{author}{\bibinfo{person}{Zhengbao Jiang}, \bibinfo{person}{Frank~F.
  Xu}, \bibinfo{person}{Luyu Gao}, \bibinfo{person}{Zhiqing Sun},
  \bibinfo{person}{Qian Liu}, \bibinfo{person}{Jane Dwivedi-Yu},
  \bibinfo{person}{Yiming Yang}, \bibinfo{person}{Jamie Callan}, {and}
  \bibinfo{person}{Graham Neubig}.} \bibinfo{year}{2023}\natexlab{}.
\newblock \showarticletitle{Active Retrieval Augmented Generation}. In
  \bibinfo{booktitle}{\emph{EMNLP}}. \bibinfo{pages}{7969--7992}.
\newblock


\bibitem[Jin et~al\mbox{.}(2025)]%
        {jin2025searchr1}
\bibfield{author}{\bibinfo{person}{Bowen Jin}, \bibinfo{person}{Hansi Zeng},
  \bibinfo{person}{Zhenrui Yue}, \bibinfo{person}{Jinsung Yoon},
  \bibinfo{person}{Sercan~{\"O}. Ar{\i}k}, \bibinfo{person}{Dong Wang},
  \bibinfo{person}{Hamed Zamani}, {and} \bibinfo{person}{Jiawei Han}.}
  \bibinfo{year}{2025}\natexlab{}.
\newblock \showarticletitle{{Search-R1}: Training {LLM}s to Reason and Leverage
  Search Engines with Reinforcement Learning}. In
  \bibinfo{booktitle}{\emph{COLM}}.
\newblock


\bibitem[Karpukhin et~al\mbox{.}(2020)]%
        {karpukhin2020dense}
\bibfield{author}{\bibinfo{person}{Vladimir Karpukhin}, \bibinfo{person}{Barlas
  O{\u{g}}uz}, \bibinfo{person}{Sewon Min}, \bibinfo{person}{Patrick Lewis},
  \bibinfo{person}{Ledell Wu}, \bibinfo{person}{Sergey Edunov},
  \bibinfo{person}{Danqi Chen}, {and} \bibinfo{person}{Wen-tau Yih}.}
  \bibinfo{year}{2020}\natexlab{}.
\newblock \showarticletitle{Dense Passage Retrieval for Open-Domain Question
  Answering}. In \bibinfo{booktitle}{\emph{EMNLP}}.
\newblock


\bibitem[Keyvan and Huang(2022)]%
        {keyvan2022how}
\bibfield{author}{\bibinfo{person}{Kimiya Keyvan} {and}
  \bibinfo{person}{Jimmy~Xiangji Huang}.} \bibinfo{year}{2022}\natexlab{}.
\newblock \showarticletitle{How to Approach Ambiguous Queries in Conversational
  Search: A Survey of Techniques, Approaches, Tools, and Challenges}.
\newblock \bibinfo{journal}{\emph{Comput. Surveys}} \bibinfo{volume}{55},
  \bibinfo{number}{6} (\bibinfo{year}{2022}), \bibinfo{pages}{1--40}.
\newblock


\bibitem[Kim et~al\mbox{.}(2023)]%
        {kim2023tree}
\bibfield{author}{\bibinfo{person}{Gangwoo Kim}, \bibinfo{person}{Sungdong
  Kim}, \bibinfo{person}{Byeongguk Jeon}, \bibinfo{person}{Joonsuk Park}, {and}
  \bibinfo{person}{Jaewoo Kang}.} \bibinfo{year}{2023}\natexlab{}.
\newblock \showarticletitle{Tree of Clarifications: Answering Ambiguous
  Questions with Retrieval-Augmented Large Language Models}. In
  \bibinfo{booktitle}{\emph{EMNLP}}. \bibinfo{pages}{996--1009}.
\newblock


\bibitem[Kobalczyk et~al\mbox{.}(2025)]%
        {kobalczyk2025active}
\bibfield{author}{\bibinfo{person}{Katarzyna Kobalczyk},
  \bibinfo{person}{Nicol{\'a}s Astorga}, \bibinfo{person}{Tennison Liu}, {and}
  \bibinfo{person}{Mihaela van~der Schaar}.} \bibinfo{year}{2025}\natexlab{}.
\newblock \showarticletitle{Active Task Disambiguation with {LLM}s}. In
  \bibinfo{booktitle}{\emph{ICLR}}.
\newblock


\bibitem[Kuhn et~al\mbox{.}(2022)]%
        {kuhn2022clam}
\bibfield{author}{\bibinfo{person}{Lorenz Kuhn}, \bibinfo{person}{Yarin Gal},
  {and} \bibinfo{person}{Sebastian Farquhar}.} \bibinfo{year}{2022}\natexlab{}.
\newblock \showarticletitle{{CLAM}: Selective Clarification for Ambiguous
  Questions with Generative Language Models}.
\newblock \bibinfo{journal}{\emph{arXiv preprint arXiv:2212.07769}}
  (\bibinfo{year}{2022}).
\newblock


\bibitem[Kwiatkowski et~al\mbox{.}(2019)]%
        {kwiatkowski2019natural}
\bibfield{author}{\bibinfo{person}{Tom Kwiatkowski},
  \bibinfo{person}{Jennimaria Palomaki}, \bibinfo{person}{Olivia Redfield},
  \bibinfo{person}{Michael Collins}, \bibinfo{person}{Ankur Parikh},
  \bibinfo{person}{Chris Alberti}, \bibinfo{person}{Danielle Epstein},
  \bibinfo{person}{Illia Polosukhin}, \bibinfo{person}{Jacob Devlin},
  \bibinfo{person}{Kenton Lee}, \bibinfo{person}{Kristina Toutanova},
  \bibinfo{person}{Llion Jones}, \bibinfo{person}{Matthew Kelcey},
  \bibinfo{person}{Ming-Wei Chang}, \bibinfo{person}{Andrew~M. Dai},
  \bibinfo{person}{Jakob Uszkoreit}, \bibinfo{person}{Quoc Le}, {and}
  \bibinfo{person}{Slav Petrov}.} \bibinfo{year}{2019}\natexlab{}.
\newblock \showarticletitle{Natural Questions: A Benchmark for Question
  Answering Research}.
\newblock \bibinfo{journal}{\emph{Transactions of the Association for
  Computational Linguistics}}  \bibinfo{volume}{7} (\bibinfo{year}{2019}).
\newblock


\bibitem[Lee et~al\mbox{.}(2023)]%
        {lee2023asking}
\bibfield{author}{\bibinfo{person}{Dongryeol Lee}, \bibinfo{person}{Segwang
  Kim}, \bibinfo{person}{Minwoo Lee}, \bibinfo{person}{Hwanhee Lee},
  \bibinfo{person}{Joonsuk Park}, \bibinfo{person}{Sang-Woo Lee}, {and}
  \bibinfo{person}{Kyomin Jung}.} \bibinfo{year}{2023}\natexlab{}.
\newblock \showarticletitle{Asking Clarification Questions to Handle Ambiguity
  in Open-Domain {QA}}. In \bibinfo{booktitle}{\emph{Findings of EMNLP}}.
  \bibinfo{pages}{11526--11544}.
\newblock


\bibitem[Lewis et~al\mbox{.}(2020)]%
        {lewis2020retrieval}
\bibfield{author}{\bibinfo{person}{Patrick Lewis}, \bibinfo{person}{Ethan
  Perez}, \bibinfo{person}{Aleksandra Piktus}, \bibinfo{person}{Fabio Petroni},
  \bibinfo{person}{Vladimir Karpukhin}, \bibinfo{person}{Naman Goyal},
  \bibinfo{person}{Heinrich K{\"u}ttler}, \bibinfo{person}{Mike Lewis},
  \bibinfo{person}{Wen-tau Yih}, \bibinfo{person}{Tim Rockt{\"a}schel},
  \bibinfo{person}{Sebastian Riedel}, {and} \bibinfo{person}{Douwe Kiela}.}
  \bibinfo{year}{2020}\natexlab{}.
\newblock \showarticletitle{Retrieval-Augmented Generation for
  Knowledge-Intensive {NLP} Tasks}. In \bibinfo{booktitle}{\emph{NeurIPS}}.
\newblock


\bibitem[Li et~al\mbox{.}(2025c)]%
        {li2025eliciting}
\bibfield{author}{\bibinfo{person}{Belinda~Z. Li}, \bibinfo{person}{Alex
  Tamkin}, \bibinfo{person}{Noah Goodman}, {and} \bibinfo{person}{Jacob
  Andreas}.} \bibinfo{year}{2025}\natexlab{c}.
\newblock \showarticletitle{Eliciting Human Preferences with Language Models}.
  In \bibinfo{booktitle}{\emph{ICLR}}.
\newblock


\bibitem[Li et~al\mbox{.}(2025a)]%
        {li2025searcho1}
\bibfield{author}{\bibinfo{person}{Xiaoxi Li}, \bibinfo{person}{Guanting Dong},
  \bibinfo{person}{Jiajie Jin}, \bibinfo{person}{Yuyao Zhang},
  \bibinfo{person}{Yujia Zhou}, \bibinfo{person}{Yutao Zhu},
  \bibinfo{person}{Peitian Zhang}, {and} \bibinfo{person}{Zhicheng Dou}.}
  \bibinfo{year}{2025}\natexlab{a}.
\newblock \showarticletitle{{Search-o1}: Agentic Search-Enhanced Large
  Reasoning Models}. In \bibinfo{booktitle}{\emph{EMNLP}}.
\newblock


\bibitem[Li et~al\mbox{.}(2025b)]%
        {li2025webthinker}
\bibfield{author}{\bibinfo{person}{Xiaoxi Li}, \bibinfo{person}{Jiajie Jin},
  \bibinfo{person}{Guanting Dong}, \bibinfo{person}{Hongjin Qian},
  \bibinfo{person}{Yongkang Wu}, \bibinfo{person}{Ji-Rong Wen},
  \bibinfo{person}{Yutao Zhu}, {and} \bibinfo{person}{Zhicheng Dou}.}
  \bibinfo{year}{2025}\natexlab{b}.
\newblock \showarticletitle{{WebThinker}: Empowering Large Reasoning Models
  with Deep Research Capability}. In \bibinfo{booktitle}{\emph{NeurIPS}}.
\newblock


\bibitem[Lindley(1956)]%
        {lindley1956measure}
\bibfield{author}{\bibinfo{person}{D.~V. Lindley}.}
  \bibinfo{year}{1956}\natexlab{}.
\newblock \showarticletitle{On a Measure of the Information Provided by an
  Experiment}.
\newblock \bibinfo{journal}{\emph{The Annals of Mathematical Statistics}}
  \bibinfo{volume}{27}, \bibinfo{number}{4} (\bibinfo{year}{1956}),
  \bibinfo{pages}{986--1005}.
\newblock


\bibitem[Min et~al\mbox{.}(2020)]%
        {min2020ambigqa}
\bibfield{author}{\bibinfo{person}{Sewon Min}, \bibinfo{person}{Julian
  Michael}, \bibinfo{person}{Hannaneh Hajishirzi}, {and} \bibinfo{person}{Luke
  Zettlemoyer}.} \bibinfo{year}{2020}\natexlab{}.
\newblock \showarticletitle{{AmbigQA}: Answering Ambiguous Open-domain
  Questions}. In \bibinfo{booktitle}{\emph{EMNLP}}.
\newblock


\bibitem[Nakano et~al\mbox{.}(2021)]%
        {nakano2021webgpt}
\bibfield{author}{\bibinfo{person}{Reiichiro Nakano}, \bibinfo{person}{Jacob
  Hilton}, \bibinfo{person}{Suchir Balaji}, \bibinfo{person}{Jeff Wu},
  \bibinfo{person}{Long Ouyang}, \bibinfo{person}{Christina Kim},
  \bibinfo{person}{Christopher Hesse}, \bibinfo{person}{Shantanu Jain},
  \bibinfo{person}{Vineet Kosaraju}, \bibinfo{person}{William Saunders},
  \bibinfo{person}{Xu Jiang}, \bibinfo{person}{Karl Cobbe},
  \bibinfo{person}{Tyna Eloundou}, \bibinfo{person}{Gretchen Krueger},
  \bibinfo{person}{Kevin Button}, \bibinfo{person}{Matthew Knight},
  \bibinfo{person}{Benjamin Chess}, {and} \bibinfo{person}{John Schulman}.}
  \bibinfo{year}{2021}\natexlab{}.
\newblock \showarticletitle{{WebGPT}: Browser-assisted question-answering with
  human feedback}.
\newblock \bibinfo{journal}{\emph{arXiv preprint arXiv:2112.09332}}
  (\bibinfo{year}{2021}).
\newblock


\bibitem[Park et~al\mbox{.}(2026)]%
        {park2026march}
\bibfield{author}{\bibinfo{person}{Jeonghyun Park}, \bibinfo{person}{Ingeol
  Baek}, \bibinfo{person}{Seunghyun Yoon}, \bibinfo{person}{Haeun Jang},
  \bibinfo{person}{Aparna Garimella}, \bibinfo{person}{Akriti Jain},
  \bibinfo{person}{Nedim Lipka}, {and} \bibinfo{person}{Hwanhee Lee}.}
  \bibinfo{year}{2026}\natexlab{}.
\newblock \showarticletitle{{MARCH}: Evaluating the Intersection of Ambiguity
  Interpretation and Multi-hop Inference}. In
  \bibinfo{booktitle}{\emph{Findings of ACL}}.
\newblock


\bibitem[Press et~al\mbox{.}(2023)]%
        {press2023measuring}
\bibfield{author}{\bibinfo{person}{Ofir Press}, \bibinfo{person}{Muru Zhang},
  \bibinfo{person}{Sewon Min}, \bibinfo{person}{Ludwig Schmidt},
  \bibinfo{person}{Noah~A. Smith}, {and} \bibinfo{person}{Mike Lewis}.}
  \bibinfo{year}{2023}\natexlab{}.
\newblock \showarticletitle{Measuring and Narrowing the Compositionality Gap in
  Language Models}. In \bibinfo{booktitle}{\emph{Findings of EMNLP}}.
  \bibinfo{pages}{5687--5711}.
\newblock


\bibitem[Qian et~al\mbox{.}(2024)]%
        {qian2024tell}
\bibfield{author}{\bibinfo{person}{Cheng Qian}, \bibinfo{person}{Bingxiang He},
  \bibinfo{person}{Zhong Zhuang}, \bibinfo{person}{Jia Deng},
  \bibinfo{person}{Yujia Qin}, \bibinfo{person}{Xin Cong},
  \bibinfo{person}{Zhong Zhang}, \bibinfo{person}{Jie Zhou},
  \bibinfo{person}{Yankai Lin}, \bibinfo{person}{Zhiyuan Liu}, {and}
  \bibinfo{person}{Maosong Sun}.} \bibinfo{year}{2024}\natexlab{}.
\newblock \showarticletitle{Tell Me More! Towards Implicit User Intention
  Understanding of Language Model Driven Agents}. In
  \bibinfo{booktitle}{\emph{ACL}}. \bibinfo{pages}{1088--1113}.
\newblock


\bibitem[Radlinski and Craswell(2017)]%
        {radlinski2017theoretical}
\bibfield{author}{\bibinfo{person}{Filip Radlinski} {and} \bibinfo{person}{Nick
  Craswell}.} \bibinfo{year}{2017}\natexlab{}.
\newblock \showarticletitle{A Theoretical Framework for Conversational Search}.
  In \bibinfo{booktitle}{\emph{CHIIR}}. \bibinfo{pages}{117--126}.
\newblock


\bibitem[Rao and Daum{\'e}~III(2018)]%
        {rao2018learning}
\bibfield{author}{\bibinfo{person}{Sudha Rao} {and} \bibinfo{person}{Hal
  Daum{\'e}~III}.} \bibinfo{year}{2018}\natexlab{}.
\newblock \showarticletitle{Learning to Ask Good Questions: Ranking
  Clarification Questions using Neural Expected Value of Perfect Information}.
  In \bibinfo{booktitle}{\emph{ACL}}.
\newblock


\bibitem[Robertson and Zaragoza(2009)]%
        {robertson2009probabilistic}
\bibfield{author}{\bibinfo{person}{Stephen Robertson} {and}
  \bibinfo{person}{Hugo Zaragoza}.} \bibinfo{year}{2009}\natexlab{}.
\newblock \showarticletitle{The Probabilistic Relevance Framework: {BM25} and
  Beyond}.
\newblock \bibinfo{journal}{\emph{Foundations and Trends in Information
  Retrieval}} \bibinfo{volume}{3}, \bibinfo{number}{4} (\bibinfo{year}{2009}).
\newblock


\bibitem[Russell and Wefald(1991)]%
        {russell1991principles}
\bibfield{author}{\bibinfo{person}{Stuart Russell} {and} \bibinfo{person}{Eric
  Wefald}.} \bibinfo{year}{1991}\natexlab{}.
\newblock \showarticletitle{Principles of metareasoning}.
\newblock \bibinfo{journal}{\emph{Artificial Intelligence}}
  \bibinfo{volume}{49}, \bibinfo{number}{1-3} (\bibinfo{year}{1991}),
  \bibinfo{pages}{361--395}.
\newblock


\bibitem[Santos et~al\mbox{.}(2010)]%
        {santos2010exploiting}
\bibfield{author}{\bibinfo{person}{Rodrygo L.~T. Santos},
  \bibinfo{person}{Craig Macdonald}, {and} \bibinfo{person}{Iadh Ounis}.}
  \bibinfo{year}{2010}\natexlab{}.
\newblock \showarticletitle{Exploiting query reformulations for web search
  result diversification}. In \bibinfo{booktitle}{\emph{WWW}}.
  \bibinfo{pages}{881--890}.
\newblock


\bibitem[Sekuli{\'c} et~al\mbox{.}(2022)]%
        {sekulic2022evaluating}
\bibfield{author}{\bibinfo{person}{Ivan Sekuli{\'c}}, \bibinfo{person}{Mohammad
  Aliannejadi}, {and} \bibinfo{person}{Fabio Crestani}.}
  \bibinfo{year}{2022}\natexlab{}.
\newblock \showarticletitle{Evaluating Mixed-initiative Conversational Search
  Systems via User Simulation}. In \bibinfo{booktitle}{\emph{WSDM}}.
\newblock


\bibitem[Stelmakh et~al\mbox{.}(2022)]%
        {stelmakh2022asqa}
\bibfield{author}{\bibinfo{person}{Ivan Stelmakh}, \bibinfo{person}{Yi Luan},
  \bibinfo{person}{Bhuwan Dhingra}, {and} \bibinfo{person}{Ming-Wei Chang}.}
  \bibinfo{year}{2022}\natexlab{}.
\newblock \showarticletitle{{ASQA}: Factoid Questions Meet Long-Form Answers}.
  In \bibinfo{booktitle}{\emph{EMNLP}}.
\newblock


\bibitem[Tao et~al\mbox{.}(2026)]%
        {tao2026discobench}
\bibfield{author}{\bibinfo{person}{Yiling Tao}, \bibinfo{person}{Shihan Deng},
  \bibinfo{person}{Meiling Tao}, \bibinfo{person}{Pengzhi Wei},
  \bibinfo{person}{Zhichao Hu}, {and} \bibinfo{person}{Zhihao Zhu}.}
  \bibinfo{year}{2026}\natexlab{}.
\newblock \showarticletitle{When Search Agents Should Ask: {DiscoBench} for
  Clarification-Aware Deep Search}.
\newblock \bibinfo{journal}{\emph{arXiv preprint arXiv:2606.27669}}
  (\bibinfo{year}{2026}).
\newblock


\bibitem[Trivedi et~al\mbox{.}(2023)]%
        {trivedi2023interleaving}
\bibfield{author}{\bibinfo{person}{Harsh Trivedi}, \bibinfo{person}{Niranjan
  Balasubramanian}, \bibinfo{person}{Tushar Khot}, {and}
  \bibinfo{person}{Ashish Sabharwal}.} \bibinfo{year}{2023}\natexlab{}.
\newblock \showarticletitle{Interleaving Retrieval with Chain-of-Thought
  Reasoning for Knowledge-Intensive Multi-Step Questions}. In
  \bibinfo{booktitle}{\emph{ACL}}. \bibinfo{pages}{10014--10037}.
\newblock


\bibitem[Wang et~al\mbox{.}(2026)]%
        {wang2026should}
\bibfield{author}{\bibinfo{person}{Hanzhao Wang}, \bibinfo{person}{Shengjie
  Liu}, {and} \bibinfo{person}{Zhengchao Wang}.}
  \bibinfo{year}{2026}\natexlab{}.
\newblock \showarticletitle{When Should {AI} Agents Ask? Clarification Requests
  Under Limited Human Attention}.
\newblock \bibinfo{journal}{\emph{arXiv preprint arXiv:2610.41129}}
  (\bibinfo{year}{2026}).
\newblock


\bibitem[Wang and Ai(2021)]%
        {wang2021controlling}
\bibfield{author}{\bibinfo{person}{Zhenduo Wang} {and} \bibinfo{person}{Qingyao
  Ai}.} \bibinfo{year}{2021}\natexlab{}.
\newblock \showarticletitle{Controlling the Risk of Conversational Search via
  Reinforcement Learning}. In \bibinfo{booktitle}{\emph{WWW}}.
\newblock


\bibitem[Wei et~al\mbox{.}(2025)]%
        {wei2025browsecomp}
\bibfield{author}{\bibinfo{person}{Jason Wei}, \bibinfo{person}{Zhiqing Sun},
  \bibinfo{person}{Spencer Papay}, \bibinfo{person}{Scott McKinney},
  \bibinfo{person}{Jeffrey Han}, \bibinfo{person}{Isa Fulford},
  \bibinfo{person}{Hyung~Won Chung}, \bibinfo{person}{Alex~Tachard Passos},
  \bibinfo{person}{William Fedus}, {and} \bibinfo{person}{Amelia Glaese}.}
  \bibinfo{year}{2025}\natexlab{}.
\newblock \showarticletitle{{BrowseComp}: A Simple Yet Challenging Benchmark
  for Browsing Agents}.
\newblock \bibinfo{journal}{\emph{arXiv preprint arXiv:2504.12516}}
  (\bibinfo{year}{2025}).
\newblock


\bibitem[Weitzman(1979)]%
        {weitzman1979optimal}
\bibfield{author}{\bibinfo{person}{Martin~L. Weitzman}.}
  \bibinfo{year}{1979}\natexlab{}.
\newblock \showarticletitle{Optimal Search for the Best Alternative}.
\newblock \bibinfo{journal}{\emph{Econometrica}} \bibinfo{volume}{47},
  \bibinfo{number}{3} (\bibinfo{year}{1979}).
\newblock


\bibitem[White et~al\mbox{.}(2021)]%
        {white2021open}
\bibfield{author}{\bibinfo{person}{Julia White}, \bibinfo{person}{Gabriel
  Poesia}, \bibinfo{person}{Robert Hawkins}, \bibinfo{person}{Dorsa Sadigh},
  {and} \bibinfo{person}{Noah Goodman}.} \bibinfo{year}{2021}\natexlab{}.
\newblock \showarticletitle{Open-domain clarification question generation
  without question examples}. In \bibinfo{booktitle}{\emph{EMNLP}}.
  \bibinfo{pages}{563--570}.
\newblock


\bibitem[Xi et~al\mbox{.}(2025)]%
        {xi2025survey}
\bibfield{author}{\bibinfo{person}{Yunjia Xi}, \bibinfo{person}{Jianghao Lin},
  \bibinfo{person}{Yongzhao Xiao}, \bibinfo{person}{Zheli Zhou},
  \bibinfo{person}{Rong Shan}, \bibinfo{person}{Te Gao},
  \bibinfo{person}{Jiachen Zhu}, \bibinfo{person}{Weiwen Liu},
  \bibinfo{person}{Yong Yu}, {and} \bibinfo{person}{Weinan Zhang}.}
  \bibinfo{year}{2025}\natexlab{}.
\newblock \showarticletitle{A Survey of {LLM}-based Deep Search Agents:
  Paradigm, Optimization, Evaluation, and Challenges}.
\newblock \bibinfo{journal}{\emph{arXiv preprint arXiv:2508.05668}}
  (\bibinfo{year}{2025}).
\newblock


\bibitem[Yao et~al\mbox{.}(2023)]%
        {yao2023react}
\bibfield{author}{\bibinfo{person}{Shunyu Yao}, \bibinfo{person}{Jeffrey Zhao},
  \bibinfo{person}{Dian Yu}, \bibinfo{person}{Nan Du}, \bibinfo{person}{Izhak
  Shafran}, \bibinfo{person}{Karthik Narasimhan}, {and} \bibinfo{person}{Yuan
  Cao}.} \bibinfo{year}{2023}\natexlab{}.
\newblock \showarticletitle{{ReAct}: Synergizing Reasoning and Acting in
  Language Models}. In \bibinfo{booktitle}{\emph{ICLR}}.
\newblock


\bibitem[Zamani et~al\mbox{.}(2020a)]%
        {zamani2020generating}
\bibfield{author}{\bibinfo{person}{Hamed Zamani}, \bibinfo{person}{Susan~T.
  Dumais}, \bibinfo{person}{Nick Craswell}, \bibinfo{person}{Paul~N. Bennett},
  {and} \bibinfo{person}{Gord Lueck}.} \bibinfo{year}{2020}\natexlab{a}.
\newblock \showarticletitle{Generating Clarifying Questions for Information
  Retrieval}. In \bibinfo{booktitle}{\emph{WWW}}.
\newblock


\bibitem[Zamani et~al\mbox{.}(2020b)]%
        {zamani2020mimics}
\bibfield{author}{\bibinfo{person}{Hamed Zamani}, \bibinfo{person}{Gord Lueck},
  \bibinfo{person}{Everest Chen}, \bibinfo{person}{Rodolfo Quispe},
  \bibinfo{person}{Flint Luu}, {and} \bibinfo{person}{Nick Craswell}.}
  \bibinfo{year}{2020}\natexlab{b}.
\newblock \showarticletitle{{MIMICS}: A Large-Scale Data Collection for Search
  Clarification}. In \bibinfo{booktitle}{\emph{CIKM}}.
  \bibinfo{pages}{3189--3196}.
\newblock


\bibitem[Zamani et~al\mbox{.}(2023)]%
        {zamani2023conversational}
\bibfield{author}{\bibinfo{person}{Hamed Zamani}, \bibinfo{person}{Johanne~R.
  Trippas}, \bibinfo{person}{Jeff Dalton}, {and} \bibinfo{person}{Filip
  Radlinski}.} \bibinfo{year}{2023}\natexlab{}.
\newblock \showarticletitle{Conversational Information Seeking}.
\newblock \bibinfo{journal}{\emph{Foundations and Trends in Information
  Retrieval}} \bibinfo{volume}{17}, \bibinfo{number}{3-4}
  (\bibinfo{year}{2023}), \bibinfo{pages}{244--456}.
\newblock


\bibitem[Zhang et~al\mbox{.}(2026)]%
        {zhang2026budget}
\bibfield{author}{\bibinfo{person}{Kexun Zhang}, \bibinfo{person}{Zifeng Wang},
  \bibinfo{person}{Jin Miao}, \bibinfo{person}{I-Hung Hsu},
  \bibinfo{person}{Jun Yan}, \bibinfo{person}{Jiefeng Chen},
  \bibinfo{person}{Rujun Han}, \bibinfo{person}{Fangyuan Xu},
  \bibinfo{person}{Yanfei Chen}, \bibinfo{person}{Ke Jiang},
  \bibinfo{person}{Samira Daruki}, \bibinfo{person}{Yi Liang},
  \bibinfo{person}{William~Yang Wang}, \bibinfo{person}{Tomas Pfister}, {and}
  \bibinfo{person}{Chen-Yu Lee}.} \bibinfo{year}{2026}\natexlab{}.
\newblock \showarticletitle{Budget-Aware Tool Use Enables Effective Agent
  Scaling}. In \bibinfo{booktitle}{\emph{COLM}}.
\newblock


\bibitem[Zhang and Choi(2025)]%
        {zhang2025clarify}
\bibfield{author}{\bibinfo{person}{Michael J.~Q. Zhang} {and}
  \bibinfo{person}{Eunsol Choi}.} \bibinfo{year}{2025}\natexlab{}.
\newblock \showarticletitle{Clarify When Necessary: Resolving Ambiguity Through
  Interaction with {LM}s}. In \bibinfo{booktitle}{\emph{Findings of NAACL}}.
\newblock


\bibitem[Zhang et~al\mbox{.}(2025a)]%
        {zhang2025modeling}
\bibfield{author}{\bibinfo{person}{Michael J.~Q. Zhang},
  \bibinfo{person}{W.~Bradley Knox}, {and} \bibinfo{person}{Eunsol Choi}.}
  \bibinfo{year}{2025}\natexlab{a}.
\newblock \showarticletitle{Modeling Future Conversation Turns to Teach {LLM}s
  to Ask Clarifying Questions}. In \bibinfo{booktitle}{\emph{ICLR}}.
\newblock


\bibitem[Zhang et~al\mbox{.}(2024b)]%
        {zhang2024clamber}
\bibfield{author}{\bibinfo{person}{Tong Zhang}, \bibinfo{person}{Peixin Qin},
  \bibinfo{person}{Yang Deng}, \bibinfo{person}{Chen Huang},
  \bibinfo{person}{Wenqiang Lei}, \bibinfo{person}{Junhong Liu},
  \bibinfo{person}{Dingnan Jin}, \bibinfo{person}{Hongru Liang}, {and}
  \bibinfo{person}{Tat-Seng Chua}.} \bibinfo{year}{2024}\natexlab{b}.
\newblock \showarticletitle{{CLAMBER}: A Benchmark of Identifying and
  Clarifying Ambiguous Information Needs in Large Language Models}. In
  \bibinfo{booktitle}{\emph{ACL}}. \bibinfo{pages}{10746--10766}.
\newblock


\bibitem[Zhang et~al\mbox{.}(2025b)]%
        {zhang2025web}
\bibfield{author}{\bibinfo{person}{Weizhi Zhang}, \bibinfo{person}{Yangning
  Li}, \bibinfo{person}{Yuanchen Bei}, \bibinfo{person}{Junyu Luo},
  \bibinfo{person}{Guancheng Wan}, \bibinfo{person}{Liangwei Yang},
  {et~al\mbox{.}}} \bibinfo{year}{2025}\natexlab{b}.
\newblock \showarticletitle{From Web Search towards Agentic Deep Research:
  Incentivizing Search with Reasoning Agents}.
\newblock \bibinfo{journal}{\emph{arXiv preprint arXiv:2506.18959}}
  (\bibinfo{year}{2025}).
\newblock


\bibitem[Zhang et~al\mbox{.}(2024a)]%
        {zhang2024ask}
\bibfield{author}{\bibinfo{person}{Xuan Zhang}, \bibinfo{person}{Yang Deng},
  \bibinfo{person}{Zifeng Ren}, \bibinfo{person}{See-Kiong Ng}, {and}
  \bibinfo{person}{Tat-Seng Chua}.} \bibinfo{year}{2024}\natexlab{a}.
\newblock \showarticletitle{Ask-before-Plan: Proactive Language Agents for
  Real-World Planning}. In \bibinfo{booktitle}{\emph{Findings of EMNLP}}.
  \bibinfo{pages}{10836--10863}.
\newblock


\bibitem[Zhang et~al\mbox{.}(2018)]%
        {zhang2018towards}
\bibfield{author}{\bibinfo{person}{Yongfeng Zhang}, \bibinfo{person}{Xu Chen},
  \bibinfo{person}{Qingyao Ai}, \bibinfo{person}{Liu Yang}, {and}
  \bibinfo{person}{W.~Bruce Croft}.} \bibinfo{year}{2018}\natexlab{}.
\newblock \showarticletitle{Towards Conversational Search and Recommendation:
  System Ask, User Respond}. In \bibinfo{booktitle}{\emph{CIKM}}.
  \bibinfo{pages}{177--186}.
\newblock


\bibitem[Zheng et~al\mbox{.}(2025)]%
        {zheng2025deepresearcher}
\bibfield{author}{\bibinfo{person}{Yuxiang Zheng}, \bibinfo{person}{Dayuan Fu},
  \bibinfo{person}{Xiangkun Hu}, \bibinfo{person}{Xiaojie Cai},
  \bibinfo{person}{Lyumanshan Ye}, \bibinfo{person}{Pengrui Lu}, {and}
  \bibinfo{person}{Pengfei Liu}.} \bibinfo{year}{2025}\natexlab{}.
\newblock \showarticletitle{{DeepResearcher}: Scaling Deep Research via
  Reinforcement Learning in Real-world Environments}. In
  \bibinfo{booktitle}{\emph{EMNLP}}. \bibinfo{pages}{414--431}.
\newblock


\bibitem[Zou et~al\mbox{.}(2023)]%
        {zou2023users}
\bibfield{author}{\bibinfo{person}{Jie Zou}, \bibinfo{person}{Mohammad
  Aliannejadi}, \bibinfo{person}{Evangelos Kanoulas},
  \bibinfo{person}{Maria~Soledad Pera}, {and} \bibinfo{person}{Yiqun Liu}.}
  \bibinfo{year}{2023}\natexlab{}.
\newblock \showarticletitle{Users Meet Clarifying Questions: Toward a Better
  Understanding of User Interactions for Search Clarification}.
\newblock \bibinfo{journal}{\emph{ACM Transactions on Information Systems}}
  \bibinfo{volume}{41}, \bibinfo{number}{1} (\bibinfo{year}{2023}).
\newblock


\end{thebibliography}
\end{document}